\documentclass[]{aastex631}
\usepackage{multirow}
\usepackage{gensymb}
\usepackage{xcolor}
\usepackage{amsmath}
\usepackage[bottom]{footmisc}
\usepackage{tikz}
\usetikzlibrary{arrows.meta, decorations.markings, angles, quotes}
\usepackage{float}
\usepackage{xcolor}

\newcommand{\msol}{M_{\odot}}
\newcommand{\rsol}{R_{\odot}}
\newcommand{\eb}{\epsilon_{\rm b}}

\begin{document}
\title{Survival and disruption of close white dwarf binaries in encounters with intermediate-mass black holes}
\correspondingauthor{Aryabrat Mahapatra}
\email{aryabratm23@iitk.ac.in}

\author{Aryabrat Mahapatra}
\affiliation{Department of Physics, Indian Institute of Technology Kanpur,
	Kanpur 208016, India}


\author{Tapobrata Sarkar}
\affiliation{Department of Physics, Indian Institute of Technology Kanpur,
	Kanpur 208016, India}

\begin{abstract}
When a close binary of compact stars encounters a black hole, the tidal field that separates it through the Hills mechanism can also disrupt the stars and drive them into collision. Here we study such encounters between a non-spinning intermediate mass black hole and a close, circular, identical white dwarf binary whose centre of mass follows bound, parabolic or hyperbolic orbits, chosen to straddle the critical eccentricities that separate bound from unbound tidal debris. In the point particle approximation, we integrate the Schwarzschild geodesic equations with Newtonian self-gravity for over a million binaries, spanning all directions of the binary spin relative to the orbital angular momentum and a range of tidal strengths. We find that the spin direction, rather than the tidal strength alone, decides which binaries survive, and that the survival fraction falls with increasing tidal strength for all three orbits, while its ordering in eccentricity is set by the orbital phase at which the binary reaches pericentre. A leading order analysis of the tidal work done by the black hole shows that the outcome is set by the net work remaining after the impulsive pericentre passage. Smoothed particle hydrodynamics simulations of selected cases show that many point-mass survivors, including the most tightly bound ones, are in reality white dwarf mergers. Partial disruption of the white dwarfs raises the kick velocities of the ejected cores, $\approx7000$--$10^4~{\rm km\,s^{-1}}$, above the point-mass prediction, and spreads the stripped debris over a far wider range of energies than that of the binary. Our results should serve as indicative benchmarks for hypervelocity white dwarfs and for the diverse transients expected from such encounters.
\end{abstract}
	
\section{Introduction}
\label{sec1}

A stellar binary that encounters a black hole (BH) is a classic three-body problem, modified by general relativity (GR) when the encounter is close. If the binary passes within its tidal radius, the tidal field of the BH can separate it: one star is captured onto a tight orbit about the BH, while its companion is ejected at high speed. This Hills mechanism is the leading explanation for the hypervelocity stars observed in the Milky Way \citep{Hills1988, Brown2015}. For close binaries of compact stars the encounter is richer, because the tidal field that separates the binary can also deform the stars, partially or fully disrupt them, and drive them into collision. The outcome is then set jointly by the binary dynamics, the stellar structure and the strong gravity of the BH, which makes such encounters a natural laboratory for studying both the binary and the BH.

Close binaries of two white dwarfs (WDs), hereafter double white dwarf (DWD) binaries, encountering intermediate-mass black holes (IMBHs; $M\sim10^2$--$10^5~\msol$) are a particularly interesting case. WDs are tidally disrupted by IMBHs but are swallowed whole by BHs more massive than $\sim10^5~\msol$, so tidal disruption events (TDEs) of WDs are a distinctive probe of IMBHs \citep{MacLeod2014}. For a DWD, moreover, all the relevant length scales coincide. For the binary considered here, two $0.5~\msol$ WDs separated by $a_0=0.0846~\rsol$, and $M=8\times10^3~\msol$, the binary tidal radius, $r_t^b\approx0.85~\rsol$, exceeds the tidal radius of each WD, $r_t^\star\approx0.36~\rsol$, by only a factor of $\approx2$, and both lie at $\sim20$--$50$ gravitational radii of the IMBH. The Hills mechanism, the tidal disruption of the individual WDs, collisions between the WDs and relativistic effects therefore all operate in the same encounter. By contrast, main-sequence binaries are separated by supermassive BHs far outside the tidal radii of their stars and in the Newtonian regime.

Globular clusters are among the most plausible hosts of IMBHs. Their high central densities favour runaway stellar collisions and repeated mergers of stellar-mass BHs, and several studies have reported evidence for IMBHs in them \citep{IMBH0, 2008ApJ...676.1008N, 2002ApJ...578L..41G}. Most notably, \cite{Haeberle2024} found seven fast-moving stars within the central $\simeq0.08$~pc of $\omega$~Centauri, implying a central BH of mass $\gtrsim8\times10^3~\msol$. Motivated by this, and as in \cite{binary1, binary2}, we adopt an IMBH of mass $M=8\times10^3~\msol$.
The same environments are expected to host many close DWD binaries, since binary evolution and frequent dynamical encounters efficiently form and harden compact binaries \citep{shara, Ivanova, Ivanova2}; a cluster of $2\times10^5~\msol$, for example, can produce $\sim10$--$20$ DWDs per Gyr \citep{Ivanova2}. By the Heggie--Hills law, encounters harden hard binaries and disrupt soft ones \citep{Heggie}, so the surviving binaries are predominantly close, and tidal dissipation and gravitational-wave emission then drive them towards circular orbits \citep{Zahn, Hut, Peters}. Observations support this picture: binaries with periods $\lesssim5$--$10$~days are nearly circular \citep{Meibom, Kirk}, ultracompact DWDs with periods of only $\sim5$--$10$~minutes are known \citep{Brown2016, Hermes}, and short-period binaries generally have eccentricities $\lesssim0.1$ \citep{Raghavan, Price-Whelan, Moe}. We therefore consider circular DWD binaries.
Mass segregation and two-body relaxation carry such binaries into the cluster core, where encounters with the IMBH are most likely. Stellar TDE rates of $\sim10^{-7}$--$10^{-6}~{\rm yr^{-1}}$ per cluster have been found for clusters hosting an IMBH \citep{Baumgardt2004}, and with core binary fractions of a few to $\sim10$ per cent \citep{Milone2012}, DWD--IMBH encounters may occur at a rate of $\sim10^{-9}$--$10^{-7}~{\rm yr^{-1}}$ per cluster \citep{binary1}. Such encounters can separate the binary or disrupt one or both WDs. Similar encounters between compact binaries and massive BHs are also expected in galactic nuclei, where relaxation and secular effects such as eccentric Kozai--Lidov oscillations can drive binaries onto loss-cone orbits \citep{Stephan2016, Stephan2019, Zhu2018, Wang2021b}, although globular clusters remain the most natural environment for the DWD--IMBH encounters considered here.

In our recent works \citep{binary1, binary2}, we identified several intriguing outcomes of such encounters for a few selected binary orientations on parabolic orbits about non-spinning and spinning IMBHs. However, a binary scattered towards the IMBH arrives with no preferred orientation relative to its orbit, so the direction of its angular momentum (spin) relative to the orbit is effectively random. Since different spin directions lead to different tidal couplings at pericentre, a systematic exploration of all spin directions may uncover a rich diversity of outcomes. The orbit about the IMBH also need not be parabolic. Within the sphere of influence of the IMBH, $r_h\sim GM/\sigma^2\sim0.1$~pc for $M=8\times10^3~\msol$ and a central velocity dispersion $\sigma\sim15$--$20~{\rm km\,s^{-1}}$, stars are bound to the IMBH rather than to the cluster, as are the fast-moving stars found in the centre of $\omega$~Centauri \citep{Haeberle2024}. Binaries scattered onto loss-cone orbits from within this region, binaries that are already bound to the IMBH after an earlier encounter, or binaries driven to high eccentricity by secular effects \citep{Stephan2016, Stephan2019} therefore approach on bound, eccentric orbits, and stars on marginally bound and marginally unbound orbits can contribute substantially to the TDE rate \citep{Hayasaki2018}. For single stars, the orbital eccentricity changes the TDE qualitatively. Below a critical eccentricity all the debris is bound and returns to the BH in a finite time, producing intense, super-Eddington accretion bursts \citep{Hayasaki2013}. Above a second critical eccentricity no debris is bound. In between, the fallback rates differ strongly from the parabolic case \citep{Hayasaki2018, Park2020, Cufari2022}. For a binary, comparing the orbital energy of its centre of mass with the spread in specific energy that the tidal field imparts to its two components gives the analogous critical eccentricities, $e_{\rm crit}^\pm=1\pm(2/\beta^b)(m_B/M)^{1/3}=1\pm0.1/\beta^b$ for our parameters. We therefore consider bound ($e=0.9$), parabolic ($e=1.0$) and hyperbolic ($e=1.1$) orbits of the centre of mass. The bound and hyperbolic orbits coincide with the critical eccentricities at $\beta^b=1$ and straddle them over the range of $\beta^b$ studied here. For $e=0.9$ both separated WDs and nearly all of their debris remain bound to the IMBH, whereas for $e=1.1$ both WDs escape and most of the debris is unbound, so the orbit decides the fate of the separated components and of the debris. These values are not meant to represent the typical eccentricities of cluster encounters, which are close to parabolic. Rather, they bracket the parabolic case in the regime where the orbit type matters.

Binary--BH encounters have been studied extensively, mostly with point-mass stars in Newtonian gravity and on parabolic orbits \citep{Hills1988, Sari, Sersante}. This is generally adequate for wide binaries around supermassive BHs. Hydrodynamic simulations of main-sequence binaries have shown that such encounters can also lead to stellar collisions and mergers \citep{Antonini2011}. Monte Carlo studies with point-mass stars and post-Newtonian gravity find that collisions occur mostly for tight, prograde binaries \citep{Sharma2026}. Relativistic effects become important for pericentres within $\sim100\,r_g$. Using a hybrid scheme that combines the exact Schwarzschild acceleration with Newtonian self-gravity of the binary, \cite{Manzaneda} found that they make stellar collisions and mergers more likely and change the ejection velocities. Close DWDs encountering IMBHs lie squarely in this regime, with $r_p\approx25$--$100\,r_g$ for the tidal strengths considered here, and their finite size and hydrodynamics are expected to matter as well. To our knowledge, however, encounters of binaries on bound and hyperbolic orbits have not been studied in the Schwarzschild spacetime, nor has the survival of close binaries been mapped over all spin directions there.

Here we investigate the survival and disruption of close DWD binaries through the Hills mechanism in encounters with a Schwarzschild IMBH on bound, parabolic and hyperbolic orbits. To this end, we evolve $\approx1.57\times10^6$ point-mass binaries in the Schwarzschild spacetime with Newtonian self-gravity. They span all directions of the binary spin, through the inclination $\vartheta_i$ and azimuth $\varphi_i$ over $0^\circ$--$180^\circ$ at a fixed orbital phase, tidal strengths $\beta^b=0.5$--$2.0$ and the three orbit types. From these we obtain the survival fraction and its dependence on orientation, tidal strength and orbit, and we use the leading-order tidal work done by the BH on the binary to diagnose how the outcome is decided. We then test the point-mass predictions with smoothed particle hydrodynamics (SPH) simulations of selected Hills-separated and surviving binaries, to identify where finite-size effects change the outcome and where the two approaches agree. These simulations reveal mergers of the two WDs and partial tidal disruption of the individual WDs, and show how both affect the kick velocities and debris energies. The results provide a more complete understanding of binary survival, disruption and exchange outcomes in globular clusters hosting IMBHs.

Section~\ref{sec:2} describes the set-up, Section~\ref{sec:frac} presents the fractional outcomes and the tidal-work analysis, Section~\ref{sec:sph} compares them with the SPH simulations, and Section~\ref{sec:summary} summarises our results.

\section{Binary--IMBH encounter set-up}\label{sec:2}
\begin{figure}[h]
	\epsscale{1.}
	\plotone{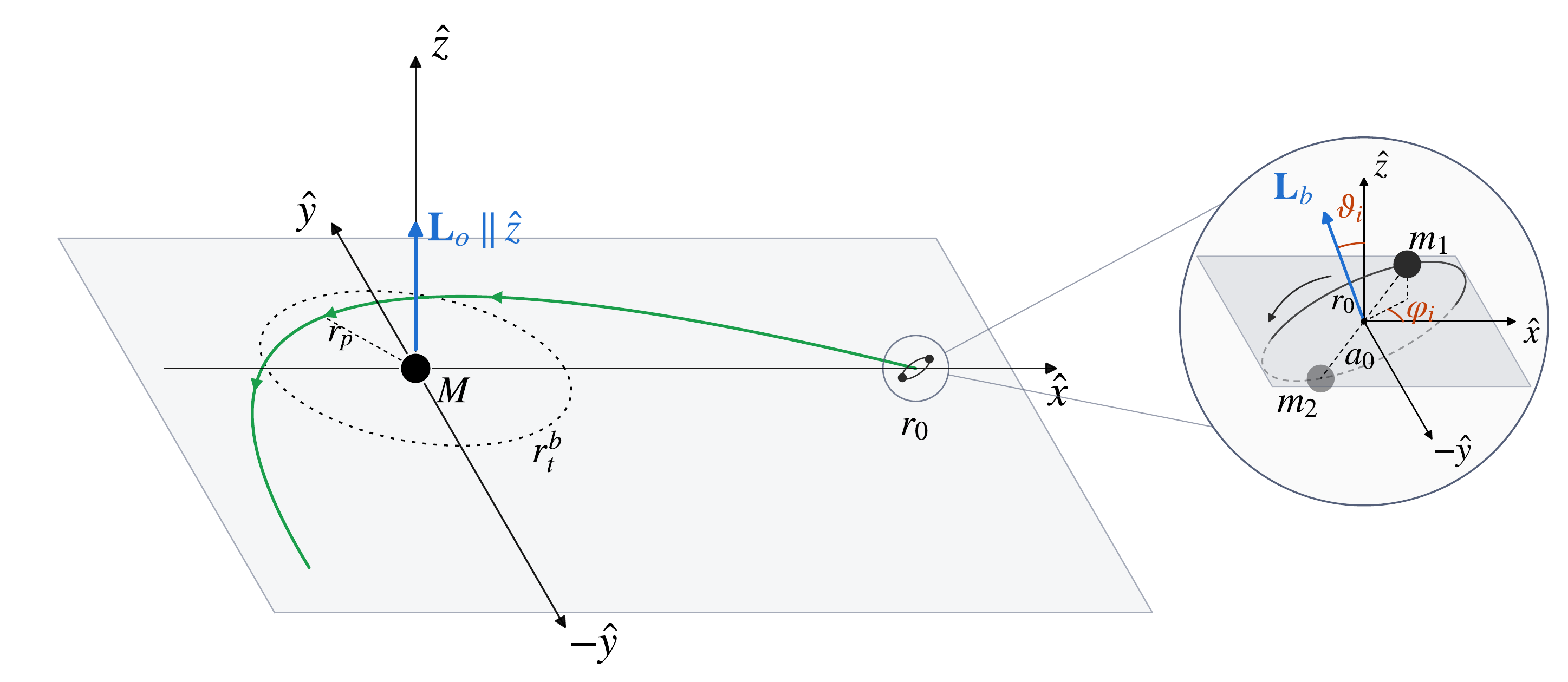}
    \caption{{\small Schematic of the set-up: a close WD binary encountering an IMBH at the origin. The binary's CM starts at $r_0$ on the $+x$ axis and moves in the $x$--$y$ plane on an elliptic ($e=0.9$), parabolic ($e=1.0$) or hyperbolic ($e=1.1$) orbit, with $\mathbf{L}_o\parallel\hat{z}$. The inset shows the initial orientation of the binary: the inclination $\vartheta_i$ between $\mathbf{L}_b$ and $\hat{z}$, and the azimuth $\varphi_i$ of the projection of $\mathbf{L}_b$ onto the $x$--$y$ plane; $m_1$ starts at the lowest point of the binary orbit ($\psi_i=0$).}}
	\label{binary_schematic}
\end{figure}

Following \cite{binary1}, we adopt the set-up shown in Figure~\ref{binary_schematic}. A close WD binary consisting of two identical WDs of masses $m_1=m_2=0.5~\msol$ and radii $R_1=R_2=0.0141~\rsol$ starts at a distance $r_0$ from a non-spinning (Schwarzschild) IMBH of mass $M=8000~\msol$ located at the origin, whose gravitational radius is $r_g=GM/c^2\approx0.017~\rsol$. The binary has total mass $m_B=m_1+m_2$ and separation $a_0=6R_1$, and we define its tidal radius as
\begin{equation}
	r_t^b = R_{\rm sep}\left(\frac{M}{m_B}\right)^{1/3}, \qquad R_{\rm sep}=\frac{a_0}{2},
\end{equation}
which gives $r_t^b\approx0.85~\rsol\approx50\,r_g$. The strength of the encounter is set by the impact factor $\beta^b=r_t^b/r_p$, so that for $\beta^b=0.5$--$2.0$ the pericentre distance ranges from $r_p\approx100\,r_g$ to $25\,r_g$.

 The initial orientation of the binary is described by three angles (Figure~\ref{binary_schematic}). The direction of the binary's angular momentum about its own CM (its spin), $\hat{\mathbf{L}}_b=(\sin\vartheta_i\cos\varphi_i,\,\sin\vartheta_i\sin\varphi_i,\,\cos\vartheta_i)$, is set by the inclination $\vartheta_i$, the angle between $\mathbf{L}_b$ and the orbital angular momentum of the CM about the BH, $\mathbf{L}_o\parallel\hat{z}$, and by the spin azimuth $\varphi_i$, the azimuth of the projection of $\mathbf{L}_b$ onto the $x$--$y$ plane, measured from the $+x$ axis. The third angle is the orbital phase $\psi_i$ of $m_1$ within the binary plane. In this work we vary only the spin direction and fix $\psi_i=0$, with $m_1$ at the lowest point of the binary orbit at $r_0$. For $\vartheta_i=0^\circ$ and $180^\circ$ the binary orbits in the $x$--$y$ plane, and $\varphi_i$ then reduces to the orbital phase used in \citet{binary1, binary2}. Since the binary rotates freely during the infall, choosing a different $r_0$ is equivalent to choosing a different $\psi_i$. Changing $\psi_i$, or equivalently $r_0$, does not change the spin direction $\hat{\mathbf{L}}_b$ relative to $\mathbf{L}_o$; it only changes where the two WDs lie on their orbit, and hence the orientation of the binary axis relative to the BH, when the binary reaches pericentre. We focus on the dependence on the spin direction, which sets whether, and how strongly, the binary rotates with or against its orbital motion about the BH. The dependence on the phase is nevertheless present: at $\vartheta_i=0^\circ$ and $180^\circ$, where $\varphi_i$ acts as the orbital phase, the outcome varies with $\varphi_i$ (Figures~\ref{e0p9}--\ref{e1p1}), and the survival fraction changes with $\psi_i$ (Appendix~\ref{app:psi}). With both fixed, the binary reaches pericentre with phase $\Omega_b t_{\rm in}$, where $\Omega_b=\sqrt{Gm_B/a_0^3}$ and $t_{\rm in}$ is the infall time from $r_0$ to $r_p$, which depends on $e$ and $\beta^b$. For equal masses, $\varphi_i\in[0^\circ,180^\circ)$ covers all spin directions, since exchanging $m_1\leftrightarrow m_2$ and reflecting $z\to-z$ maps $\varphi_i\to\varphi_i+180^\circ$. A binary with $\vartheta_i=0^\circ$ ($180^\circ$) rotates prograde (retrograde) with respect to its orbit about the BH. Exploring all spin directions serves two purposes. First, it shows how likely the Hills mechanism is at a given tidal strength, for both bound and unbound CM orbits. Second, it identifies the orientations for which the two WDs (mostly in surviving binaries) approach each other closely enough to overfill their Roche lobes or collide, where hydrodynamical effects, absent from the point-mass treatment, become important.

We place the CM of the circular binary at $r_0=10\,r_t^b$ for $e=1.0$ and $1.1$, and at $r_0=5\,r_t^b$ for $e=0.9$, since the apocentre of the bound orbit, $19\,r_t^b/\beta^b$, falls below $10\,r_t^b$ for $\beta^b\gtrsim1.9$. At these distances the tidal field of the IMBH is negligible compared with the binary's self-gravity. The CM lies on the $+x$ axis ($\phi_0=0$).
 Because the spacetime is spherically symmetric, we may take the CM orbit to lie in the equatorial plane, $\theta_0=\pi/2$ and $\dot{\theta}_0=0$. In Schwarzschild coordinates $(t,r,\theta,\phi)$,
\begin{equation}\label{metric}
	ds^2 = -\left(1 - \frac{2r_g}{r}\right) c^2\,dt^2 + \left(1 - \frac{2r_g}{r}\right)^{-1} dr^2 + r^2\left(d\theta^2 + \sin^2\theta\,d\phi^2\right),
\end{equation}
the CM geodesic has a conserved specific energy $\epsilon$ (including the rest-mass energy, so that $\epsilon=c^2$ for a particle at rest at infinity) and specific angular momentum $l$. For a given $r_p$ and $e$ these are 
\begin{eqnarray}\label{eq:esp}
	\epsilon &=& c^2 \sqrt{\frac{p^2 - 4 p r_g + 4 r_g^2 (1 - e^2)}{p\,[\,p - (3+e^2)\,r_g\,]}}, \\
	l^2 &=& \frac{c^2\, r_g\, p^2}{p - (3+e^2)\,r_g},
\end{eqnarray}
where $p=r_p(1+e)$ is the semi-latus rectum. The initial CM velocity then follows from
\begin{eqnarray}
	\dot{r}_0 &=& -\frac{c^2}{\epsilon} \left(1 - \frac{2 r_g}{r_0}\right) \sqrt{\frac{\epsilon^2 - c^4}{c^2} + \frac{2GM}{r_0} - \frac{l^2}{r_0^2} \left(1 - \frac{2 r_g}{r_0}\right)}, \\
	\dot{\phi}_0 &=& \frac{c^2}{\epsilon} \left(1 - \frac{2 r_g}{r_0}\right) \frac{l}{r_0^2},
\end{eqnarray}
where dots denote derivatives with respect to the coordinate time $t$ and the minus sign selects the infalling branch.

Next, we transform these initial CM position, $(r_0, ~\theta_0,~\phi_0)$ and velocity, $(\dot{r}_0,~\dot{\theta}_0,~\dot{\phi}_0)$, from polar coordinates  to cartesian coordinates, $\mathbf{x}_0\equiv(x_0,~y_0,~z_0)$ and $\mathbf{v}_0\equiv(\dot{x}_0, \dot{y}_0, \dot{z}_0)$ respectively.  Relative to these coordinates, we set the initial positions and velocities of the binary components. These are further given in terms of inclination $\vartheta_i$ and spin azimuth $\varphi_i$ (for $\psi_i=0$) through a generalized rotation\footnote{we obtain this transformation using two successive rotations; first about $\hat{z}$ by $\varphi_i$ from the $x$-axis, then about a direction that is perpendicular to the direction of the line joining the two components, $\hat{a} = (-\sin\varphi_i, \cos\varphi_i, 0)$ by $\vartheta_i$.} in the following form
\begin{eqnarray}\label{eq:init_x}
\text{Initial positions of each component:}	&&~~\mathbf{x}_{ai} = \mathbf{x}_{0} \pm \frac{m_{b}}{m_a + m_b}a_0 \Big( \cos\vartheta_i\cos\varphi_i,\; \cos\vartheta_i\sin\varphi_i,\; -\sin\vartheta_i\Big),\\
\text{Initial velocities of each component:}  &&	~~\	\mathbf{v}_{ai} = \mathbf{v}_{0} \pm \sqrt{\frac{G m_{b}}{2a_0}} \Big( -\sin\varphi_i,\; \cos\varphi_i,\; 0 \Big).
\end{eqnarray}
where $a,b\in\{1,2\}$ with $a\neq b$ and $i=1,2,3$ gives the corresponding component of the cartesian coordinates. The separation in Equation~(\ref{eq:init_x}) lies along $\hat{\mathbf{e}}_\vartheta=(\cos\vartheta_i\cos\varphi_i,\cos\vartheta_i\sin\varphi_i,-\sin\vartheta_i)$ and the relative velocity along $\hat{\mathbf{e}}_\varphi=(-\sin\varphi_i,\cos\varphi_i,0)$, so that $\hat{\mathbf{L}}_b=\hat{\mathbf{e}}_\vartheta\times\hat{\mathbf{e}}_\varphi$. A non-zero $\psi_i$ would rotate both vectors by $\psi_i$ about $\hat{\mathbf{L}}_b$. Next, in the following section, with these initialization, we study the evolution of the binary system in the desired trajectory with all different initial orientation about the IMBH.

\section{Fractional Outcomes}\label{sec:frac}

In this section, we solve the equations of motion for $\approx1.57\times10^6$ point-mass DWD binaries ($181\times181=32761$ points on the $(\vartheta_i,\varphi_i)$ grid, $16$ values of $\beta^b$ and three orbits) encountering a non-spinning IMBH. The equation of motion for each component is
\begin{eqnarray}\label{eom}
	\ddot{x}^i_a = - \left( g^{i\lambda} - g^{0\lambda} \dot{x}^i \right)_a \left[ \left( \frac{\partial g_{\mu\lambda}}{\partial x^\nu} - \frac{1}{2} \frac{\partial g_{\mu\nu}}{\partial x^{\lambda}} \right) \dot{x}^{\mu} \dot{x}^{\nu} \right]_a - \frac{G m_b}{|x^i_a - x^i_b|^3} (x^i_a - x^i_b).
\end{eqnarray}
Here, $g_{\mu\nu}$ are the metric elements of the Schwarzschild spacetime geometry given in Equation \ref{metric}. The first term describes the motion of the point masses in the background of the BH, and the second term describes the mutual self-gravity of the two components of the binary, with masses $m_1$ and $m_2$. The second term is treated in the Newtonian limit, which is a very good approximation because the size of the binary is small compared with the characteristic curvature scale of the BH spacetime at the site of the encounter. We quantify this with the dimensionless ratio
\begin{equation}\label{alpha}
	\alpha = \frac{a_0}{\mathcal{R}}, \quad \text{where the local radius of curvature is} \quad \mathcal{R}=\left(\frac{r}{r_g}\right)^{3/2}r_g~.
\end{equation}
For our parameters, $\mathcal{R}=125~r_g$ at pericentre, which gives $\alpha\simeq0.04$. Since $\alpha\ll1$, relativistic corrections arising from the external curvature across the binary are expected to be small. We have verified this for the present configuration in \cite{binary2} by including the leading-order post-Newtonian ($\mathtt{PN}$) correction to the self-gravity. To illustrate the dynamics around the Schwarzschild BH, Appendix~\ref{trajectories} shows representative point-mass trajectories obtained by solving Equation~(\ref{eom}) for different tidal strengths and eccentricities.

Our main goal here is to understand how the Hills mechanism drives the binary components into an exchange interaction with the BH, and how this depends on the spin direction $(\vartheta_i,\varphi_i)$ and tidal strength. To this end, we send the binaries past the BH on both bound and unbound orbits and analyse the outcome of their first encounter. To assess quantitatively whether a binary remains bound after the encounter, we treat the two stars as point masses and compute their relative specific orbital energy,
\begin{eqnarray}\label{ebind}
	\epsilon_{\rm b}=\frac{1}{2}v_{12}^2 - \frac{G(m_1 + m_2)}{r_{12}}~,
\end{eqnarray}
where $v_{12}$ and $r_{12}$ are the relative velocity and separation of the two components, respectively. We evaluate the final binding energy, $\epsilon_{\rm bf}\equiv\epsilon_{\rm b}(t_{\rm f})$, at $t_{\rm f}=8\,t_p$ (where $t_p$ is the coordinate time at which the CM reaches pericentre), after the binary has passed pericentre and is far away from the BH. We classify a binary as a survivor if $\epsilon_{\rm bf}<0$ and as Hills-separated (disrupted) if $\epsilon_{\rm bf}>0$. A survivor is thus a binary that is not separated by the Hills mechanism and remains a bound pair after the encounter, irrespective of whether the two WDs subsequently stay detached or merge. Since the internal pericentre of a survivor cannot exceed $a_f=Gm_B/(2|\epsilon_{\rm bf}|)$, survivors with $\epsilon_{\rm bf}<-Gm_B/(2a_{\rm merge})\simeq-13.4~\epsilon_\odot$, where $a_{\rm merge}\approx2.6\,R_1$ is the separation at which the WDs fill their Roche lobes (Section~\ref{sec:sph}), necessarily undergo mass transfer, and those with $\epsilon_{\rm bf}<-Gm_B/[2(R_1+R_2)]\simeq-17.7~\epsilon_\odot$ necessarily collide. In the point-mass treatment these appear as hardened binaries, whereas in reality the two WDs merge.

\begin{figure}[H]
	\epsscale{1.2}
	\plotone{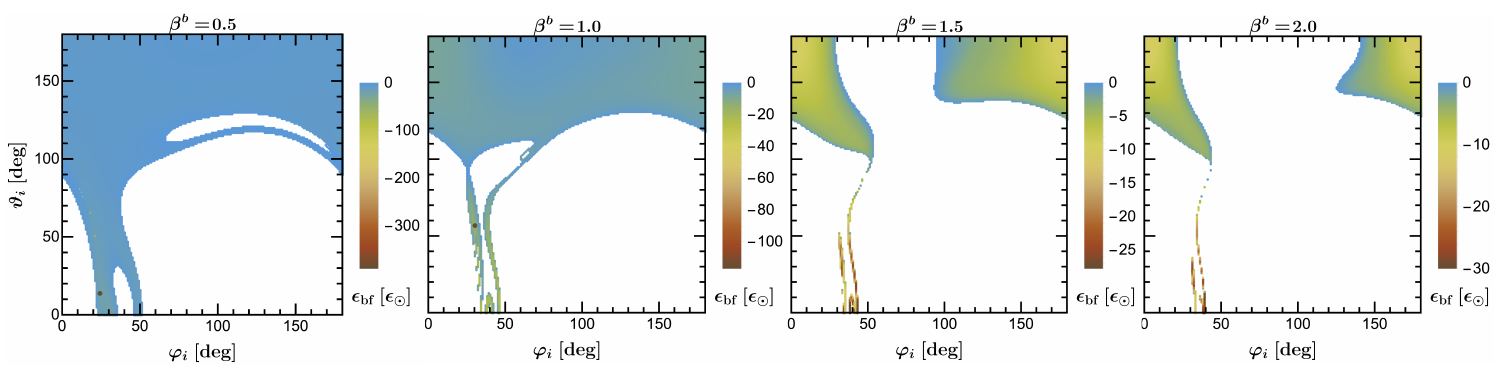}
	\caption{{\small Final binding energy, $\epsilon_{\rm bf}$, in units of $\epsilon_{\odot}=GM_{\odot}/R_{\odot}$, of all the initially configured binaries spanning all spin directions, with $\vartheta_i\in[0^\circ,180^\circ]$ and $\varphi_i\in[0^\circ,180^\circ]$, moving in an eccentric orbit $e=0.9$ around the IMBH for tidal strengths $\beta^b=0.5,~1.0,~1.5$, and $2.0$ (left to right). Coloured regions denote surviving binaries ($\epsilon_{\rm bf}<0$), while white regions denote disrupted binaries ($\epsilon_{\rm bf}>0$).}}
	\label{e0p9}
\end{figure}

\begin{figure}[H]
	\epsscale{1.2}
	\plotone{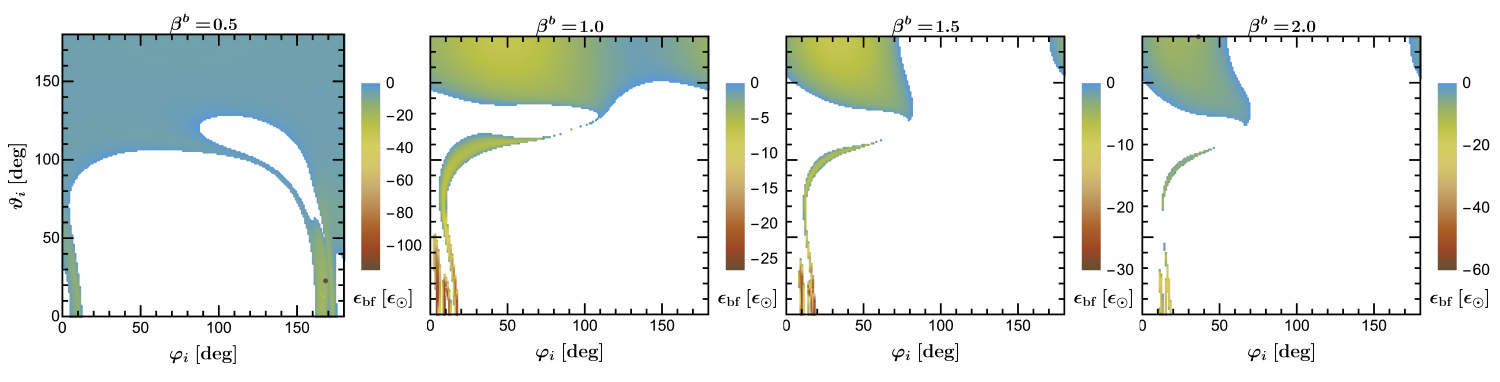}
	\caption{{\small Final binding energy, $\epsilon_{\rm bf}$, of all the initially configured binaries spanning all spin directions, with $\vartheta_i\in[0^\circ,180^\circ]$ and $\varphi_i\in[0^\circ,180^\circ]$, moving in a parabolic orbit $e=1.0$ around the IMBH for tidal strengths $\beta^b=0.5,~1.0,~1.5$, and $2.0$ (left to right). }}
	\label{e1p0}
\end{figure}

\begin{figure}[H]
	\epsscale{1.2}
	\plotone{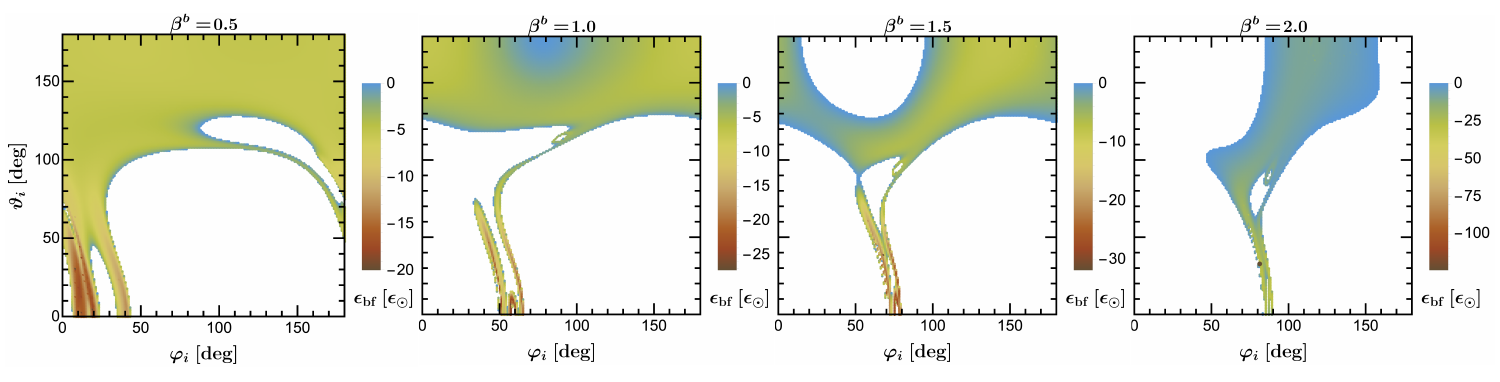}
	\caption{{\small Final binding energy, $\epsilon_{\rm bf}$, of all the initially configured binaries spanning all spin directions, with $\vartheta_i\in[0^\circ,180^\circ]$ and $\varphi_i\in[0^\circ,180^\circ]$, moving in a hyperbolic orbit $e=1.1$ around the IMBH for tidal strengths $\beta^b=0.5,~1.0,~1.5$, and $2.0$ (left to right).}}
	\label{e1p1}
\end{figure}

In Figures \ref{e0p9}, \ref{e1p0}, and \ref{e1p1}, we plot the final binding energy of all the initially configured binaries spanning all spin directions, with $\vartheta_i$ from $0^\circ$ to $180^\circ$ and $\varphi_i$ from $0^\circ$ to $180^\circ$ in steps of $1^\circ$ ($181\times181=32761$ binaries per panel). The column $\varphi_i=180^\circ$ duplicates $\varphi_i=0^\circ$ (Section~\ref{sec:2}); omitting it changes the survival fractions only negligibly. The coloured regions correspond to surviving binaries ($\epsilon_{\rm bf}<0$), with the energy scaled by $\epsilon_{\odot}=GM_{\odot}/R_{\odot}$. The white regions correspond to disrupted binaries ($\epsilon_{\rm bf}>0$). As the tidal strength $\beta^b$ increases from $0.5$ to $2.0$, more binaries are disrupted, and the white region grows accordingly.

In Figure~\ref{e0p9} ($e=0.9$), 15390, 12092, 6739 and 4076 of the 32761 binaries survive at $\beta^b=0.5$, $1.0$, $1.5$ and $2.0$, respectively. Binaries with $\vartheta_i\gtrsim130^\circ$ survive for all $\varphi_i$ at $\beta^b\leq1.0$, but disrupted regions open up even at these inclinations at $\beta^b=1.5$ and $2.0$.

For the parabolic orbit (Figure~\ref{e1p0}), 15650, 8477, 4048 and 3322 binaries survive. The survival fraction at $\beta^b=0.5$ is comparable to that for $e=0.9$, but for $\beta^b\geq1.0$ the disrupted region is noticeably larger. At $\beta^b=0.5$ binaries with $\vartheta_i\gtrsim105^\circ$ largely survive, apart from a disrupted island at $\vartheta_i\sim100^\circ$--$125^\circ$, $\varphi_i\sim85^\circ$--$160^\circ$. The protected region shrinks to $\vartheta_i\gtrsim130^\circ$ at $\beta^b=1.0$ and to $\varphi_i\lesssim80^\circ$ ($70^\circ$) at $\beta^b=1.5$ ($2.0$). At low inclinations only narrow streaks survive, and they fragment as $\beta^b$ increases.

For the hyperbolic orbit (Figure~\ref{e1p1}), 16208, 11400, 9424 and 6568 binaries survive, more than for the parabolic orbit at every $\beta^b$. At $\beta^b=0.5$ the bound region resembles those of the other two orbits, including the disrupted island at $\vartheta_i\sim105^\circ$--$125^\circ$. At $\beta^b=1.5$ a disrupted hole opens at high inclinations ($\vartheta_i\gtrsim130^\circ$, $\varphi_i\approx50^\circ$--$110^\circ$), leaving a V-shaped band of survivors. At $\beta^b=2.0$ the survivors are confined to a wedge at $\vartheta_i\gtrsim85^\circ$, $\varphi_i\gtrsim50^\circ$, and a narrow tail extending to low inclinations.

Across all three orbits, binaries with higher inclinations are generally less prone to disruption, while the most tightly bound survivors lie in narrow, low-inclination structures. A notable trend in the hyperbolic case is that the low-inclination surviving tail shifts steadily towards larger $\varphi_i$ as $\beta^b$ increases, from $\varphi_i\sim10^\circ$--$40^\circ$ at $\beta^b=0.5$ to $\varphi_i\sim85^\circ$--$90^\circ$ at $\beta^b=2.0$. This is not observed for the eccentric and parabolic orbits, where only a few binary phases avoid the Hills mechanism at low inclinations. For those orbits, the surviving tail remains at nearly fixed phase, $\varphi_i\approx30^\circ$--$45^\circ$ for $e=0.9$ and $\varphi_i\approx5^\circ$--$15^\circ$ for $e=1.0$. Finally, at the fixed phase $\psi_i=0^\circ$, the surviving fraction does not vary monotonically with the orbital eccentricity. At $\beta^b=0.5$, nearly half of the binaries survive for all three orbits ($47.0\%$, $47.8\%$, and $49.5\%$ for $e=0.9$, $1.0$, and $1.1$, respectively). 
Hence, at a given tidal strength, the spin direction rather than the strength of the tide decides which binaries survive: survivors and Hills-separated binaries lie side by side on the $(\vartheta_i,\varphi_i)$ grid. In particular, binaries whose spin is strongly anti-aligned with the orbital angular momentum (retrograde, $\vartheta_i\gtrsim110^\circ$--$130^\circ$) survive for nearly all $\varphi_i$ at $\beta^b\leq1.0$, but this protection is progressively lost at $\beta^b=1.5$ and $2.0$, where disrupted regions open up even at high inclination.
For $\beta^b\geq1.0$, the parabolic orbit yields the fewest survivors. The hyperbolic orbit yields the most for $\beta^b\geq1.5$, whereas at $\beta^b=1.0$ the eccentric orbit retains slightly more ($36.9\%$ against $34.8\%$).

\begin{figure}[h]
	\epsscale{0.6}
	\plotone{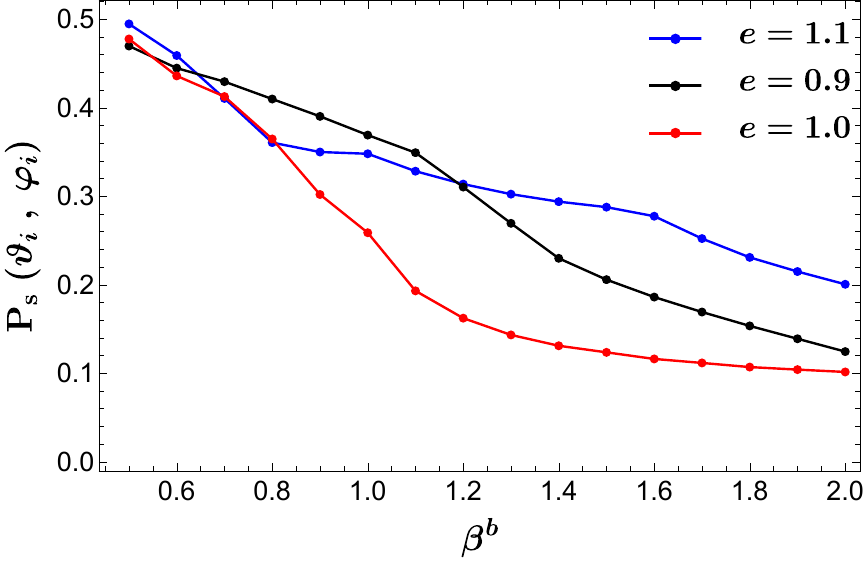}
	\caption{{\small Survival fraction ${\rm P_s}$ of DWD binaries against tidal strength $\beta^b$, for elliptical ($e=0.9$), parabolic ($e=1.0$) and hyperbolic ($e=1.1$) approach orbits, at orbital phase $\psi_i=0^\circ$. At each $\beta^b$, ${\rm P_s}$ is the fraction of the $32761$ binaries on the $(\vartheta_i,\varphi_i)$ grid with $\epsilon_{\rm bf}<0$ at $t_{\rm f}$. The dependence on $\psi_i$ is shown in Appendix~\ref{app:psi}.}}
	\label{BinFraction}
\end{figure}

Further, we have verified that weighting each grid point by the solid angle it represents, $\propto\sin\vartheta_i$, changes the individual survival fractions but preserves their dependence on $\beta^b$ and the ordering between the three orbit types, and that computing them on a coarser grid with $5^\circ$ steps changes them by $\lesssim0.02$ (Appendix~\ref{app:psi}).


To examine these survival fractions at intermediate tidal strengths, in Fig.~\ref{BinFraction} we compute the survival fraction ${\rm P_s}$, the fraction of the $32761$ binaries on the $(\vartheta_i,\varphi_i)$ grid that survive, from $\beta^b=0.5$ to $2.0$ in steps of $0.1$. All three orbit types show an overall decline in ${\rm P_s}$ with increasing $\beta^b$, but the manner of the decline differs markedly. The parabolic case ($e=1.0$) falls most steeply, dropping from $\approx0.48$ to $\approx0.16$ between $\beta^b=0.5$ and $1.2$ before saturating near $0.10$. The bound case ($e=0.9$) declines more gradually and retains an inflection near $\beta^b\approx1.1$--$1.4$, while the unbound case ($e=1.1$) declines most slowly and becomes the most survivable beyond $\beta^b\approx1.2$, ending at $\approx0.20$ at $\beta^b=2.0$. The three curves are nearly degenerate at $\beta^b\lesssim0.7$, and the $e=0.9$ and $e=1.1$ curves cross twice, near $\beta^b\approx0.7$ and $1.2$. Beyond the second crossing the ordering is unambiguous and persists to $\beta^b=2.0$: ${\rm P_s}(e=1.1) > {\rm P_s}(e=0.9) > {\rm P_s}(e=1.0)$. At this orbital phase, parabolic encounters are therefore the most destructive for $\beta^b\gtrsim1$, with both bound and unbound orbits surviving more readily at the same tidal strength. In Appendix~\ref{app:psi} we repeat this calculation for other orbital phases $\psi_i$ on a coarser grid. For every $\psi_i$ and every orbit, ${\rm P_s}$ decreases with increasing $\beta^b$, but its value and the ordering between the three orbits depend on $\psi_i$. At $\psi_i=90^\circ$, for example, the parabolic orbit is the most survivable for $\beta^b\gtrsim1$. The ordering in $e$ therefore reflects the phase, $\psi_i+\Omega_b t_{\rm in}$, at which each orbit brings the binary to pericentre (Section~\ref{sec:2}), rather than the type of orbit itself. Since our aim is to understand how the outcome depends on the spin direction at different tidal strengths, we fix $\psi_i=0^\circ$ throughout for definiteness.

To understand the sensitivity of the outcome to $\vartheta_i$ and $\varphi_i$ seen in Figs.~\ref{e0p9}--\ref{e1p1}, we compute in the following section the work done on the binary by the tidal field of the IMBH.

%

\subsection{Tidal work on the binary}

As the binary system evolves in the BH background, it undergoes continuous changes in the binary separation due to the energy deposited by the tidal force by the BH. Differentiating Equation~(\ref{ebind}) gives the rate of change of the binding energy,
\begin{eqnarray}\label{eq:debdt}
	\frac{d\epsilon_{\rm b}}{dt}  = \delta_{ij} v_{12}^i\ddot{x}_{12}^j + \frac{G m_B}{r_{12}^2}\dot{r}_{12}
\end{eqnarray}
where $r_{12}=|x_1^i - x_2^i|$, $\dot{r}_{12} = \delta_{ij}x_{12}^i v_{12}^j/r_{12}$ and $m_B=m_1 + m_2$. 
We rewrite the equation of motion of each component, Equation~(\ref{eom}), as
\begin{eqnarray}
	\ddot{x}^i_a = A^i(x_a^i, \dot{x}_a^i) - \frac{Gm_b}{r_{ab}^3}x_{ab}^i
\end{eqnarray}

The relative acceleration between $m_1$ and $m_2$ will then become
\begin{equation}\label{eq:rel_acc}
	\ddot{x}^i_{12} = A_1^i - A_2^i - \frac{Gm_B}{r_{12}^3}x_{12}^i
\end{equation}
Substituting Equation~(\ref{eq:rel_acc}) into Equation~(\ref{eq:debdt}), the self-gravity terms cancel exactly, leaving
\begin{eqnarray}\label{eq:debdt2}
	\frac{d\epsilon_{\rm b}}{dt} = \delta_{ij} v_{12}^{i}(A_1^j - A_2^j)
\end{eqnarray}

This tells the role of binary's self-gravity is internal, where it redistributes energy between the kinetic and potential terms of Equation~(\ref{ebind}) but does no net work on $\eb$. Only the external field of the BH can change the binary's binding energy. Consequently, we can simply construct the tidal tensor without the self-gravity term. We can derive the tidal gravitational field in the same way as it is done for an individual star by taking the Taylor expansion about its centre of mass in the Schwarzschild spacetime \citep[e.g.][]{Tejeda2015}. Similarly, we can take the Taylor expansion of both components of the binary system about their centre of mass in both position and velocity. For an equal-mass binary, the coordinates of the components are related to those of the centre of mass, $(x_0^i,\dot{x}_0^i)$, by
\begin{equation}\label{eq:positions}
	x^i_{1,2} = x^i_{\rm 0} \pm \tfrac{1}{2} x_{12}^i ,
	\qquad
	\dot{x}^i_{1,2} = \dot{x}^i_{\rm 0} \pm \tfrac{1}{2}v_{12}^i .
\end{equation}
Expanding $A^i$ about $(x_0^i,\dot{x}_0^i)$ to first order gives
\begin{equation}
	A^i(x_a^i, \dot{x}_a^i) \simeq \left.A^i\right|_{(x_0^i, \dot{x}_0^i)} + (x_a^j - x_0^j) \left.\frac{\partial A^i}{\partial x^j}\right|_{(x_0^i, \dot{x}_0^i)} + (\dot{x}_a^j - \dot{x}_0^j) \left.\frac{\partial A^i}{\partial \dot{x}^j}\right|_{(x_0^i, \dot{x}_0^i)} 
\end{equation}

In the difference of these expansions between the two components, only the odd-order terms survive: for equal masses the zeroth- and second-order terms cancel. To leading order,
\begin{equation}
	A^i_1 - A^i_2 \simeq x_{12}^j ~C^i{}_j	+  v_{12}^j ~\tilde{C}^i{}_j,
\end{equation}
and the first neglected term is of third order, smaller than the retained one by a factor $\sim(r_{12}/r)^2$. The tidal tensors $C^i{}_j$ and $\tilde{C}^i{}_j$ are evaluated at the centre of mass,
\begin{equation}\label{eq:Cij}
	C^i{}_j \equiv \left.\frac{\partial A^i}{\partial x^j}\right|_{(x_0^i, \dot{x}_0^i)} ,
	\qquad
	\tilde{C}^i{}_j \equiv \left.\frac{\partial A^i}{\partial \dot{x}^j}\right|_{(x_0^i, \dot{x}_0^i)} .
\end{equation}

To leading order, Equation~(\ref{eq:debdt2}) then gives the rate of tidal work,
\begin{equation}\label{eq:debdt-Final}
	\frac{dW_{\rm T}}{dt} \equiv \delta_{ij} ~v_{12}^i~ x_{12}^k~ C^j{}_k + \delta_{ij}~ v_{12}^i ~v_{12}^k~ \tilde{C}^j{}_k
\end{equation}

The first term is the tidal work in the usual sense; the external tidal field acting along the separation, doing work against the relative motion. The second is a quadratic form in $v_{12}$, so only the symmetric part of $\tilde{C}^j{}_k$ contributes. It arises from the velocity dependence of the geodesic acceleration and has no Newtonian counterpart.

Integrating Equation~(\ref{eq:debdt-Final}) along the trajectory, starting from the initial binding energy, we define
\begin{equation}\label{eq:W}
	W_{\rm T}(t) \equiv \epsilon_{\rm b0} + \int_{0}^{t}
	\delta_{ij}~v_{12}^i~\left[  x_{12}^k~ C^j{}_k
	+ v_{12}^k~ \tilde{C}^j{}_k \right]\;dt' ,
\end{equation}
so that $W_{\rm T}(0)=\epsilon_{\rm b0}$. We use $W_{\rm T}$ as a leading-order diagnostic of the outcome: a binary is classified as Hills-separated if $W_{\rm T}(t_{\rm f})>0$ and as bound otherwise.

\begin{figure}[H]
	\gridline{\fig{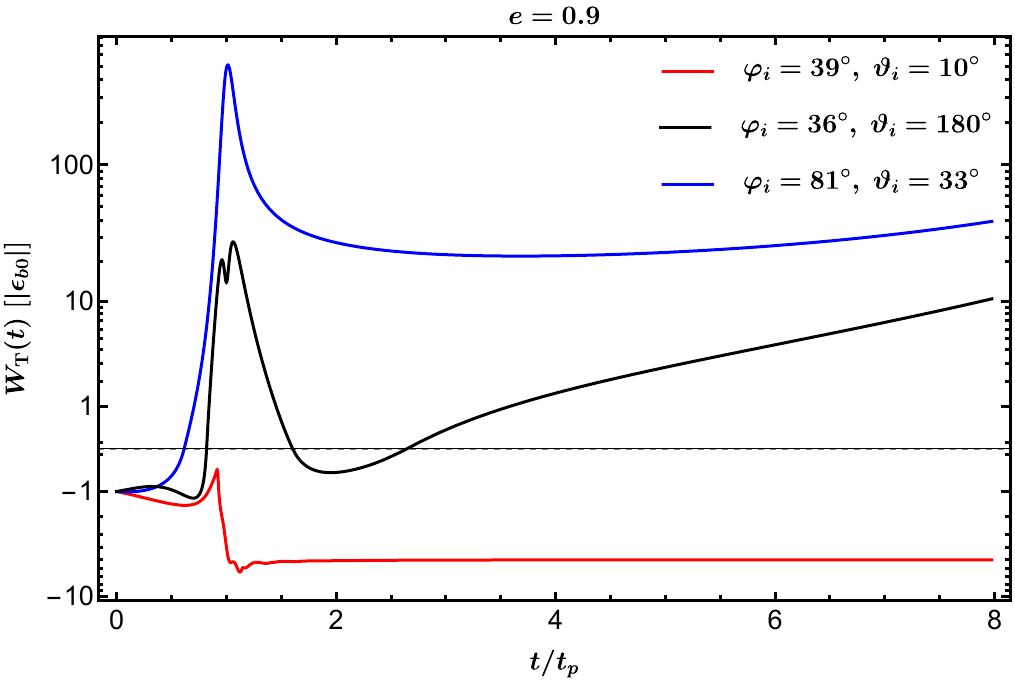}{0.35\textwidth}{(a)}
		\fig{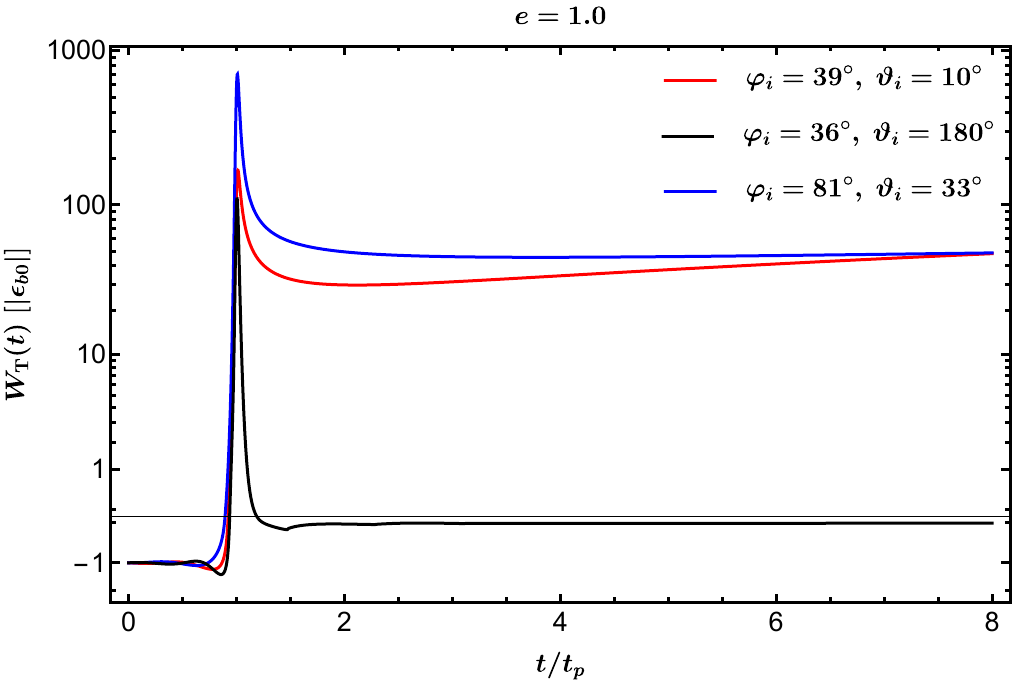}{0.35\textwidth}{(b)}
		\fig{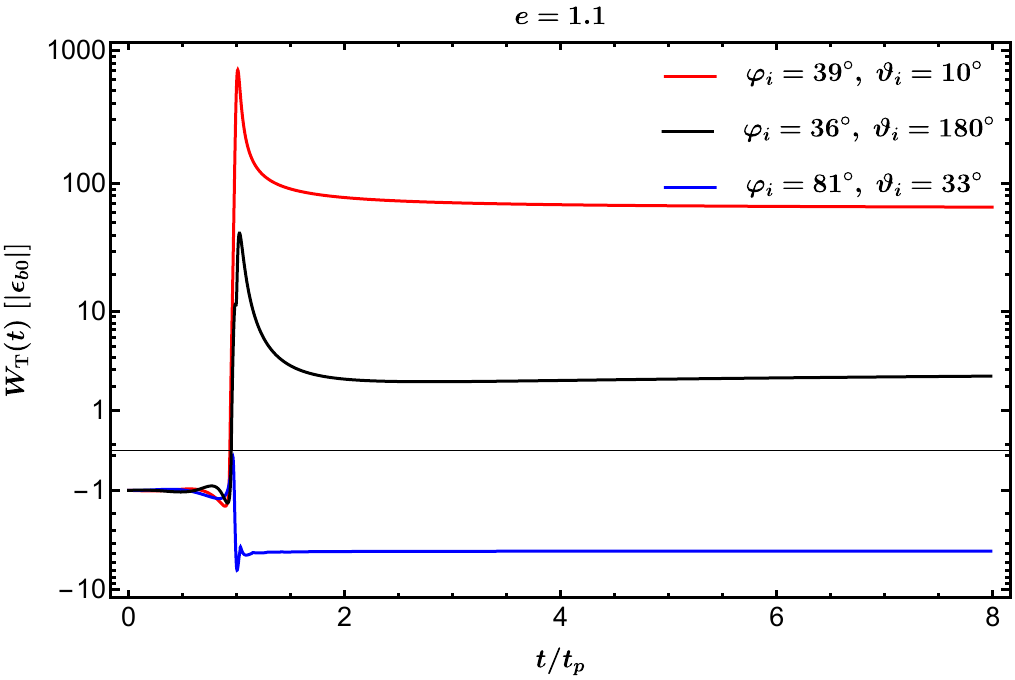}{0.35\textwidth}{(c)}}
	\caption{{\small Leading-order tidal-work diagnostic $W_{\rm T}(t)$ (Equation~\ref{eq:W}), in units of $|\epsilon_{\rm b0}|$, as a function of $t/t_p$ for $\beta^b=2.0$ and (a) $e=0.9$, (b) $e=1.0$ and (c) $e=1.1$. Each panel shows the same three spin orientations, $(\varphi_i,\vartheta_i)=(39^\circ,10^\circ)$ (red), $(36^\circ,180^\circ)$ (black) and $(81^\circ,33^\circ)$ (blue). The vertical axis is logarithmic in $|W_{\rm T}|$ with the sign retained. The horizontal line marks $W_{\rm T}=0$, which separates bound ($W_{\rm T}<0$) from Hills-separated ($W_{\rm T}>0$) binaries. In each panel exactly one orientation survives: $(39^\circ,10^\circ)$ for $e=0.9$, $(36^\circ,180^\circ)$ for $e=1.0$ and $(81^\circ,33^\circ)$ for $e=1.1$.}}
	\label{TW3}
\end{figure}

We test Equation~(\ref{eq:W}) in Figure~\ref{TW3} for three spin orientations at $\beta^b=2.0$. They are chosen so that each orientation survives at only one of the three eccentricities and is Hills-separated at the other two. For all nine cases, the sign of $W_{\rm T}(t_{\rm f})$ at $t_{\rm f}=8\,t_p$ reproduces the outcome of the direct integration in the $\beta^b=2.0$ panels of Figures~\ref{e0p9}, \ref{e1p0} and \ref{e1p1}. By $t_{\rm f}$, $W_{\rm T}$ has either saturated (bound binaries) or keeps growing as the two components of a Hills-separated binary move apart.

The curves show how the outcome is decided. Far from the BH, $W_{\rm T}$ stays at $\epsilon_{\rm b0}$, because the tidal field is too weak to do work on the binary. Within $\approx0.3\,t_p$ of pericentre, the BH does work impulsively and $W_{\rm T}$ rises to $10$--$10^3\,|\epsilon_{\rm b0}|$. Most of this work is returned as the binary recedes. What decides the outcome is the net work left after pericentre, not the peak. For example, the surviving binary in panel (b) reaches a peak comparable to that of the Hills-separated red curve, yet ends bound. The net work depends on the orbital phase at which the binary meets the tidal field, relative to its spin direction. The same orientation therefore survives at one eccentricity and is separated at another, because changing $e$ changes the time taken to reach pericentre and hence the orbital phase there. For the survivors in panels (a) and (c), $W_{\rm T}$ settles at $\approx-4$ to $-5\,|\epsilon_{\rm b0}|$, i.e., the BH extracts energy from the binary, whereas for the survivor at $e=1.0$ it ends only slightly below zero. For $e=0.9$, the outcome is settled later than for $e\geq1$: the black curve in panel (a) becomes briefly bound at $t\approx2\,t_p$ before the tide of the BH unbinds it. This is why we evaluate $\epsilon_{\rm bf}$ at $t_{\rm f}=8\,t_p$. The outcome is therefore set by how the spin direction couples to the tidal field during the brief pericentre passage, not by the peak strength of that field.

\section{Beyond point masses: Hydrodynamic outcomes of surviving and disrupted binaries}\label{sec:sph}

We now follow selected encounters with our SPH code, which evolves the full hydrodynamics of each WD. The numerical algorithm was developed by us \citep{Banerjee2023, Garain2023, binary1}, inspired by the publicly available code PHANTOM \citep{2018PASA}, and has been extensively tested against many available results, often obtained with PHANTOM itself. To construct a single stable WD, we follow the method of \cite{Garain2023}. The SPH particles are distributed by stretch mapping \citep{1994MmSAI..65.1013H} to reproduce the density profile of a carbon--oxygen WD in hydrostatic equilibrium, and the star is then relaxed until it satisfies the virial condition, with deviations below $1\%$. The DWD binary is built from two such relaxed WDs and placed exactly as described in Section~\ref{sec:2}. As in \cite{binary2}, the closest approach in all our runs is $r_p\geq25\,r_g$ (reached at $\beta^b=2.0$), so the stellar hydrodynamics can be treated as non-relativistic, and our hybrid scheme, which integrates Schwarzschild geodesics together with Newtonian self-gravity of the fluid, is expected to be robust.

The point-mass energies of Section~\ref{sec:frac} identify which survivors must come into contact, but they cannot describe what happens once the two WDs interact or are themselves tidally stripped. The SPH simulations address precisely these aspects, which lie beyond the point-mass treatment. First, they follow how the specific energies of the two WDs evolve through the encounter and through the contact itself. Second, they show that a surviving binary turns abruptly into a single stellar object: once the WDs merge, their energies collapse onto that of the CM and the remnant moves on the CM geodesic about the IMBH, whereas the point masses continue to exchange energy at every unphysical internal pericentre. Third, at large $\beta^b$ the WDs are partially disrupted, and their self-bound cores follow different dynamics from the corresponding point masses: the bound core ends up more tightly bound, and the kick velocity of the ejected core changes. Fourth, the material stripped from the WDs is spread over a range of energies much wider than the energy split of the binary, because the tidal spread across each WD adds to the separation of the two WDs. Two physical processes are responsible for these differences. First, for some combinations of $\varphi_i$ and $\vartheta_i$, mostly among the surviving binaries, the encounter drives the two WDs close enough to interact directly. We take the WDs to merge once the primary fills its Roche lobe \citep[as in][]{Pandey2026}, of radius \citep{Eggleton}
\begin{equation}
	R_{L,1} = \frac{0.49\,q^{2/3}}{0.6\,q^{2/3}+\ln(1+q^{1/3})}\,a, \qquad q=\frac{m_1}{m_2},
\end{equation}
that is, once the separation drops below $a_{\rm merge}$, defined by $R_{L,1}(a_{\rm merge})=R_1$. For $q=1$ this gives $a_{\rm merge}\approx2.6\,R_1\approx0.037~\rsol$. Point masses can reach separations far below this. Second, at large $\beta^b$ the WDs are themselves partially disrupted. Each WD has a tidal radius $r_t^\star=R_1(M/m_1)^{1/3}\approx0.36~\rsol$, and at pericentre its own penetration factor is $\beta_\star\approx r_t^\star/(r_p\mp a_0/2)$ for the WD on the near (far) side of the BH. This gives $\beta_\star\approx0.4$ at $\beta^b=1.0$, $0.6$--$0.7$ at $\beta^b=1.5$ and $0.75$--$0.95$ at $\beta^b=2.0$. Since partial disruption of a $\gamma=5/3$ polytrope sets in at $\beta_\star\approx0.6$ \citep{Guillochon2013}, the WDs are not disrupted at $\beta^b=1.0$, while stellar disruption becomes increasingly important at $\beta^b=1.5$ and $2.0$.

\subsection{Specific energies of the binary components}\label{sec:esp}

\begin{figure}[h]
	\epsscale{1.2}
	\plotone{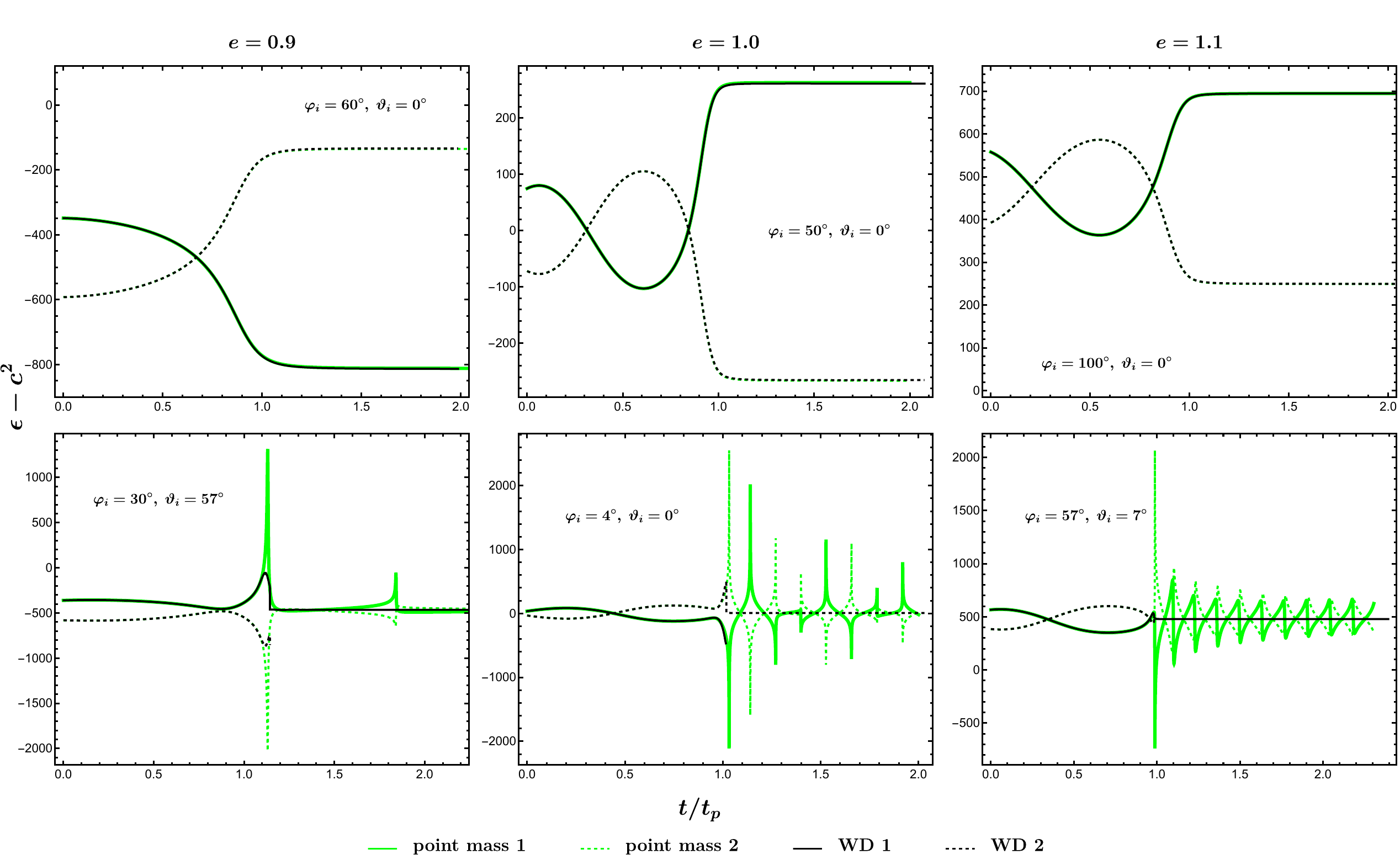}
	\caption{{\small Specific energy $\epsilon'=\epsilon-c^2$ (in units of $\epsilon_\odot=GM_\odot/R_\odot$) of the two binary components versus time in units of the CM pericentre time $t_p$, for $\beta^b=1.0$ and $e=0.9$, $1.0$ and $1.1$ (left to right). Green: point masses (solid $m_1$, dashed $m_2$); black: SPH WDs (solid WD\,1, dashed WD\,2). Top row: orientations for which the binary is separated by the Hills mechanism; bottom row: orientations for which the point-mass binary survives. The values of $(\varphi_i,\vartheta_i)$ are given in each panel. At this $\beta^b$ the WDs are not tidally disrupted.}}
	\label{esp}
\end{figure}

We first show how the energies of the WDs evolve and how a surviving binary becomes a single object. We compare the point-mass and SPH evolution through the specific energy of each component relative to the BH. For a particle at distance $r_a$ with radial velocity $\dot r_a$ and angular velocity $\Omega_a=|\mathbf{x}_a\times\mathbf{v}_a|/r_a^2$,
\begin{equation}\label{eq:esp_inst}
	\epsilon_a = \frac{c^2\left(1-\dfrac{2r_g}{r_a}\right)}{\sqrt{\left(1-\dfrac{2r_g}{r_a}\right)-\dfrac{\dot r_a^2}{c^2(1-2r_g/r_a)}-\dfrac{r_a^2\Omega_a^2}{c^2}}}\,,
\end{equation}
which reduces to Equation \ref{eq:esp} along a geodesic. We use $\epsilon'_a\equiv\epsilon_a-c^2$, the specific energy without the rest-mass contribution, in units of $\epsilon_\odot=GM_\odot/R_\odot$. For the SPH outcomes, the specific energy of each WD is the mass-weighted average of Equation~(\ref{eq:esp_inst}) over its SPH particles,
\begin{equation}\label{eq:esp_wd}
	\epsilon_{\rm WD} = \frac{\sum_{j} m_j\,\epsilon_j}{\sum_{j} m_j},
\end{equation}
where $m_j$ and $\epsilon_j$ are the mass and specific energy of the $j$-th particle belonging to that WD.
Figure~\ref{esp} shows $\epsilon'_a(t)$ at $\beta^b=1.0$, where neither WD is tidally disrupted ($\beta_\star\approx0.4$), so any difference between the two treatments is due to the finite size of the WDs alone.

The top row shows binaries separated by the Hills mechanism, and here the point-mass and SPH curves are indistinguishable. Before pericentre, $\epsilon'_1$ and $\epsilon'_2$ oscillate in antiphase about the CM energy $\epsilon'_{\rm cm}$ as the stars orbit each other. Near pericentre the tidal field splits them, and after $t\approx1.1\,t_p$ each WD moves on its own geodesic with constant $\epsilon'_a$. The split is symmetric about $\epsilon'_{\rm cm}\simeq-473$, $0$ and $+473\,\epsilon_\odot$ for $e=0.9$, $1.0$ and $1.1$, as expected for equal masses. The CM orbit decides the fate of the separated WDs: for $e=0.9$ both remain bound to the IMBH ($\epsilon'\approx-810$ and $-135\,\epsilon_\odot$), for $e=1.0$ one WD is captured and its companion is ejected ($\epsilon'\approx\mp262\,\epsilon_\odot$), and for $e=1.1$ both escape ($\epsilon'\approx250$ and $695\,\epsilon_\odot$). Since the WDs separate long before their surfaces come close, their finite size plays no role, and the point-mass treatment is accurate for Hills-separated binaries.

The bottom row shows binaries that survive in the point-mass treatment, and here the two treatments differ strongly. After pericentre the point-mass binary is hardened and highly eccentric, with internal pericentres far below $a_{\rm merge}$ and even below $R_1+R_2$. At each of these the internal velocity is large and reverses direction within a short time, so $\epsilon'_1$ and $\epsilon'_2$ show sharp mirror-image spikes that recur with the new internal orbital period. Real WDs cannot approach so closely, hence, in the SPH outcomes at $\beta^b=1.0$ they collide and merge at their first close approach, at $t\approx t_p$, for all three orbits. At $\beta^b\geq1.5$, where the WDs are also partially disrupted, this holds for $e=0.9$ and $1.0$, whereas for $e=1.1$ the two WDs remain a close bound pair (Section~\ref{sec:dmde}). After the merger both curves collapse onto a single constant value equal to $\epsilon'_{\rm cm}$, the remnant moves on the CM geodesic and behaves as a single WD of mass $\approx m_B$ orbiting the IMBH. The cases $(\varphi_i,\vartheta_i)$ shown in the bottom row are survivors from the low-inclination tails in Figures~\ref{e0p9}--\ref{e1p1}, which the point-mass integration finds to be among the most tightly bound.
The most tightly bound point-mass survivors are therefore mergers in reality. The spin direction thus decides not only whether the binary survives, but also whether point masses suffice: orientations that are Hills-separated split cleanly, whereas surviving orientations drive the WDs into contact and merger.

\subsection{Stellar disruption in Hills-separated binaries}\label{sec:kick}

\begin{figure}[h]
	\epsscale{1.}
	\plotone{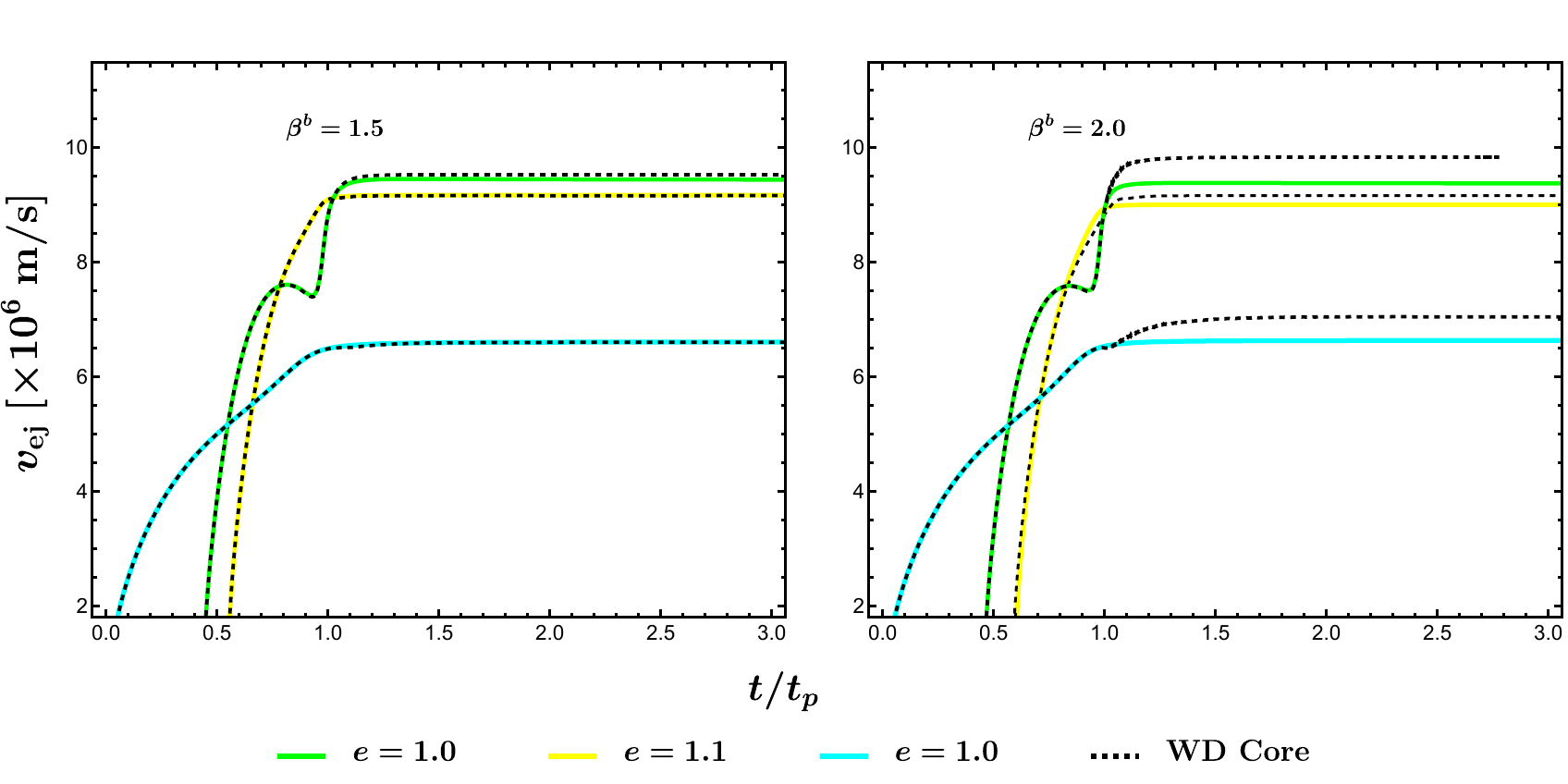}
	\caption{{\small Kick velocity $v_{\rm ej}$ (Equation~\ref{eq:vej}) of the ejected WD versus $t/t_p$, for $\beta^b=1.5$ (left) and $2.0$ (right). Coloured lines: point masses for $e=1.0$ (green), $1.1$ (yellow) and $0.9$ (cyan); black dotted lines: SPH WD cores.}}
	\label{v_eject}
\end{figure}

\begin{figure}[h]
	\epsscale{1.1}
	\plotone{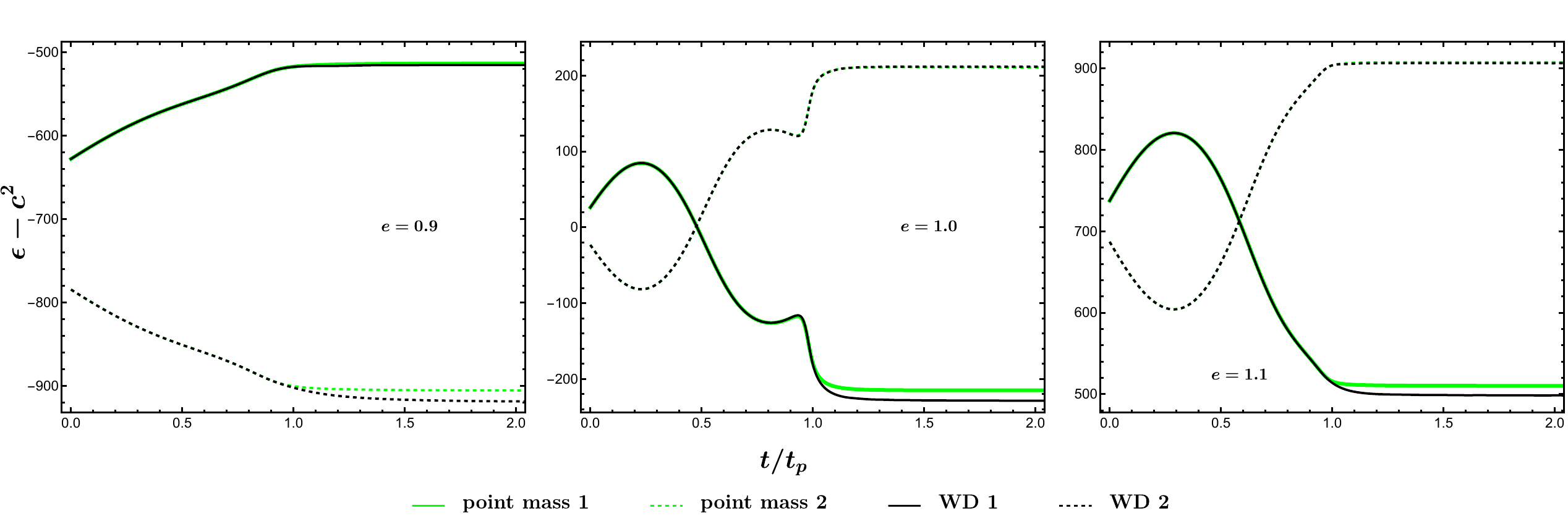}
	\caption{{\small Same as Figure~\ref{esp}, but for $\beta^b=1.5$ and Hills-separated binaries with $(\varphi_i,\vartheta_i)=(0^\circ, 0^\circ)$ for $e=0.9$, $1.0$ and $1.1$ (left to right). The core of the lower-energy WD, which is partially disrupted, ends up more bound than the corresponding point mass.}}
	\label{esp_b1p5}
\end{figure}

We next show how partial disruption alters the dynamics of the cores. At $\beta^b\geq1.5$ the WDs are partially disrupted. To isolate this effect, we consider only Hills-separated binaries, in which the WDs do not collide. We define the kick velocity of the ejected WD from the specific energy it gains,
\begin{equation}\label{eq:vej}
	v_{\rm ej}(t)=\sqrt{2\left[\epsilon_a(t)-\epsilon_a(0)\right]}\,,
\end{equation}
where for the SPH outcomes $\epsilon_a(t)$ is the specific energy of the self-bound core of the WD and $\epsilon_a(0)$ that of the whole WD at the start. The rest mass cancels in Equation~(\ref{eq:vej}). Note that $v_{\rm ej}$ measures the velocity gained in the encounter, for $e=1.1$ the WD escapes with a larger speed at infinity, $\sqrt{2\epsilon'_a}$, while for $e=0.9$ the ``ejected'' WD remains bound to the IMBH ($\epsilon'_a<0$; Figure~\ref{esp_b1p5}).
Figure~\ref{v_eject} compares $v_{\rm ej}$ of the point mass and the SPH core. At $\beta^b=1.5$ the two agree to within $\sim1\%$, with $v_{\rm ej}\approx9500$, $9150$ and $6600~{\rm km\,s^{-1}}$ for $e=1.0$, $1.1$ and $0.9$: the ejected WD, on the far side of the BH, has $\beta_\star\approx0.6$ and loses little mass. At $\beta^b=2.0$ ($\beta_\star\approx0.75$) the cores receive an extra kick just after pericentre, reaching $v_{\rm ej}\approx9850$, $9200$ and $7050~{\rm km\,s^{-1}}$, compared with $9400$, $9000$ and $6650~{\rm km\,s^{-1}}$ for the point masses, an increase of about $5$, $2$ and $6\%$. This extra kick comes from the asymmetric mass loss of the partially disrupted WD, which pushes its surviving core \citep{Manukian2013, Tejeda2015}. Stellar disruption therefore adds to the Hills kick and raises the velocities of ejected WD cores above the point-mass prediction.

The captured WD, which is on the near side of the BH at the split, is affected more. Figure~\ref{esp_b1p5} shows the specific energies at $\beta^b=1.5$, where this WD has $\beta_\star\approx0.7$, beyond the onset of partial disruption. For all three orbits, the higher-energy WD follows the point-mass curve, while the core of the lower-energy WD ends up more bound than the point mass by $\approx12$--$15\,\epsilon_\odot$, i.e., $\epsilon'\approx-920$ instead of $-905$ ($e=0.9$), $-228$ instead of $-215$ ($e=1.0$) and $499$ instead of $511\,\epsilon_\odot$ ($e=1.1$, where both WDs escape). Partial disruption thus moves the two cores further apart in energy than the Hills mechanism alone: the captured core is more tightly bound, and at $\beta^b=2.0$ the ejected core also leaves faster.

\subsection{Energy spread of the debris}\label{sec:dmde}

\begin{figure}[h]
	\epsscale{1.1}
	\plotone{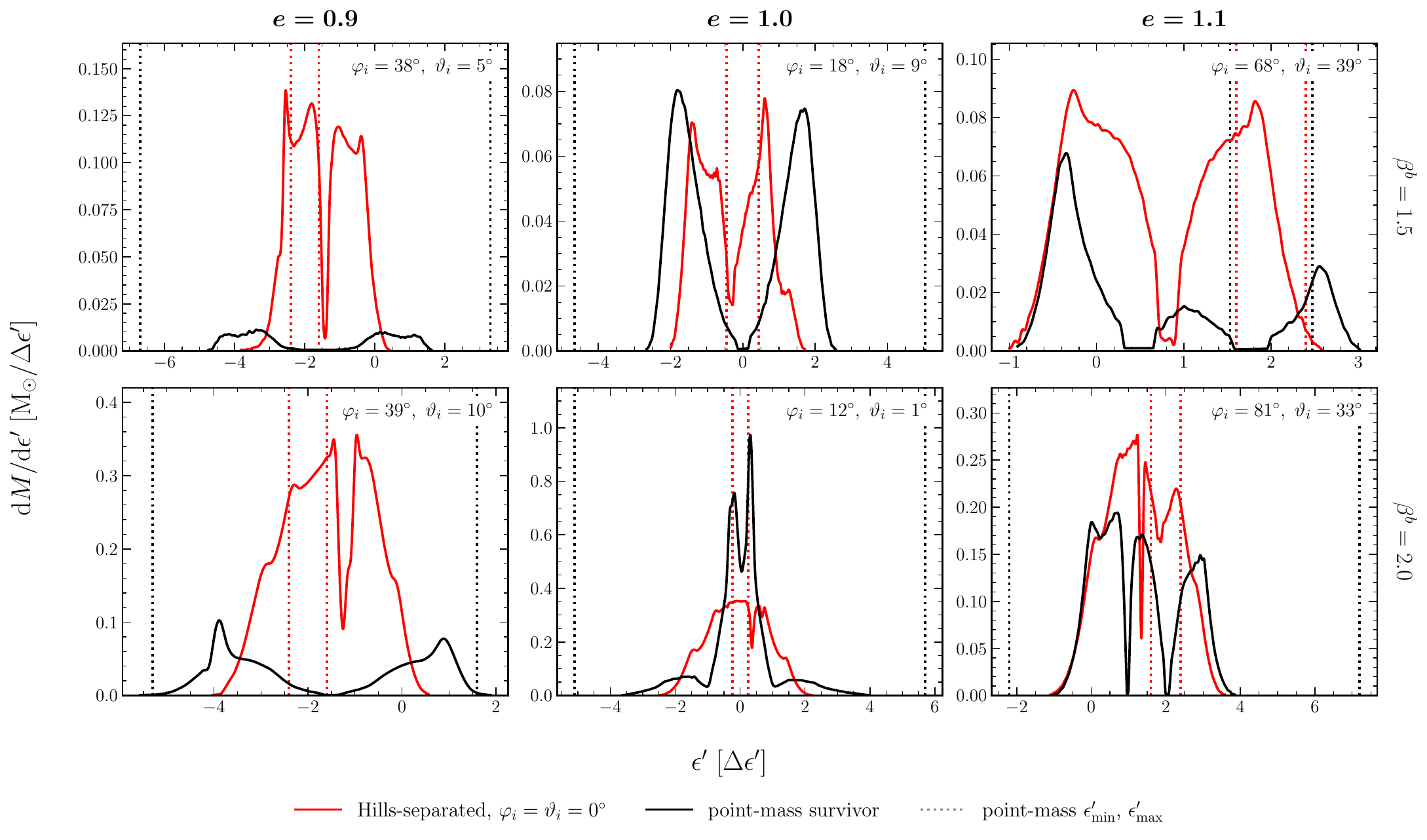}
	\caption{{\small Distribution of specific energy, $dM/d\epsilon'$, of the debris stripped from the WDs (self-bound cores excluded) for $\beta^b=1.5$ (top row) and $2.0$ (bottom row), and for $e=0.9$, $1.0$ and $1.1$ (left to right). Energies are in units of $\Delta\epsilon'\equiv GM(R_1+R_{\rm sep})/(r_t^b)^2\approx630\,\epsilon_\odot$. Red: Hills-separated binaries, $(\varphi_i,\vartheta_i)=(0^\circ,0^\circ)$; black: binaries that survive as point masses, with $(\varphi_i,\vartheta_i)$ given in each panel. Vertical dotted lines of the same colour mark the minimum and maximum specific energies reached by the corresponding point masses.}}
	\label{dmde}
\end{figure}

Finally, we compare the energy spread of the stripped debris with that of the binary. Figure~\ref{dmde} shows the distribution of specific energy, $dM/d\epsilon'$, of the debris, excluding the self-bound cores, for $\beta^b=1.5$ and $2.0$, after the distribution has frozen. Both the tidal field of the IMBH and the interaction between the two WDs shape it: the WDs may be partially disrupted and then interact, or collide first and then be disrupted. We express energies in units of $\Delta\epsilon'\equiv GM(R_1+R_{\rm sep})/(r_t^b)^2\approx630\,\epsilon_\odot$, the frozen-in spread for a single star \citep{Hayasaki2018} with the stellar radius replaced by the largest distance of stellar material from the binary CM, $R_1+R_{\rm sep}$, and the tidal radius by $r_t^b$. In these units the CM orbit has $\epsilon'_{\rm cm}=(e-1)\,\beta^b(M/m_B)^{1/3}R_{\rm sep}/[2(R_1+R_{\rm sep})]$, i.e. $\mp1.1$ for $\beta^b=1.5$ and $\mp1.5$ for $\beta^b=2.0$ at $e=0.9$ and $1.1$, and zero for $e=1.0$. The vertical dotted lines mark the minimum and maximum energies reached by the two point masses for the same orientation, so their separation is $\max|\epsilon_1-\epsilon_2|$.

For the Hills-separated binaries ($\varphi_i=\vartheta_i=0^\circ$, red), both WDs are partially disrupted and two cores survive; the narrow dips mark the energies of the excluded cores. The debris is spread over $\approx3.5$--$5\,\Delta\epsilon'$, much wider than the separation of the two point masses ($\lesssim0.9\,\Delta\epsilon'$), because the debris of each WD is spread about its own core energy by $\Delta\epsilon'_\star\approx GMR_1/r_p^2=(\beta^b)^2R_1/(R_1+R_{\rm sep})\,\Delta\epsilon'$, i.e. $\approx0.6$ and $1.0\,\Delta\epsilon'$ for $\beta^b=1.5$ and $2.0$. The spread is thus set by the disruption of the individual WDs rather than by the energy exchanged within the binary. The two rows differ mainly in the amount of debris. At $\beta^b=1.5$ each WD passes at $\beta_\star\approx0.6$--$0.7$ and the pair loses only $0.14$--$0.29\,M_\odot$, whereas at $\beta^b=2.0$ ($\beta_\star\approx0.75$--$0.95$) it loses $0.65$--$0.87\,M_\odot$. The $\beta^b=1.5$ distributions therefore carry $\approx3$--$6$ times less mass, although their widths are similar.

For the binaries that survive as point masses (black), $\max|\epsilon_1-\epsilon_2|$ is set by the deep internal pericentres of the hardened binary, which real WDs cannot reach. In the SPH runs the two WDs instead collide or interact strongly, and the outcome depends on $e$:
\begin{itemize}
\item For $e=0.9$, in both bound cases the WDs collide and merge into a single object of $0.97$ ($\beta^b=1.5$) and $0.79\,M_\odot$ ($\beta^b=2.0$), shedding only $0.03$ and $0.21\,M_\odot$, compared with $0.29$ and $0.82\,M_\odot$ for the Hills-separated pair. This small amount of debris is ejected in the collision while the WDs move with large internal velocities, and it keeps these energies. Its distribution is therefore bimodal and extends to $\epsilon'\approx-4.5$ and $+1.5\,\Delta\epsilon'$, comparable to the point-mass range.
\item For $e=1.0$, the WDs collide first, and the merged object is then tidally disrupted as a single star. At $\beta^b=1.5$, $(18^\circ,9^\circ)$, the merged remnant retains $0.83\,M_\odot$. The $0.17\,M_\odot$ of debris shows the double-peaked distribution typical of a single-star disruption, symmetric about $\epsilon'_{\rm cm}=0$, with peaks at $\approx\pm1.8\,\Delta\epsilon'$. This is wider than the debris of the Hills-separated pair but well inside the point-mass range. At $\beta^b=2.0$, $(12^\circ,1^\circ)$, most of the debris lies within $\pm0.5\,\Delta\epsilon'$ of $\epsilon'_{\rm cm}$, with wings to $\approx\pm4\,\Delta\epsilon'$.
\item For $e=1.1$, the WDs do not merge. Both are partially disrupted, as in a Hills-separated binary, and two cores survive (the two dips): $0.45$ and $0.49\,M_\odot$ at $\beta^b=1.5$, and $0.19$ and $0.33\,M_\odot$ at $\beta^b=2.0$. Unlike the Hills-separated pair, however, the cores remain bound to each other and evolve so close together that the tidal arms stripped from the two WDs interact. The case $\beta^b=1.5$, $(68^\circ,39^\circ)$, is unique: the pair loses only $0.06\,M_\odot$, concentrated in two groups around the energies of the two cores. At $\beta^b=2.0$, $(81^\circ,33^\circ)$, the pair loses $0.48\,M_\odot$ (versus $0.65\,M_\odot$ when Hills-separated). Its distribution closely follows the Hills-separated one and is far narrower than the point-mass range.
\end{itemize}

In summary, whenever the WDs are disrupted as individual stars, the debris is spread over a wider range than the separation of the two point masses, because each WD adds its own spread. This holds both for Hills-separated binaries and for pairs that stay bound ($e=1.1$). When the WDs collide, the binary turns into a single object. Either most of the mass ends in the merged core and only a little collision ejecta is released ($e=0.9$), or the merged object is subsequently disrupted as a single star ($e=1.0$). In both cases the debris spread does not exceed the point-mass range, which is set by internal pericentres that real WDs never reach. At fixed $\beta^b$ and $e$, the spin orientation therefore also shapes the debris: a Hills-separated orientation yields two partial disruptions, whereas a surviving one yields a merger with little ejecta, a merger followed by disruption, or a bound pair with interacting tidal arms.

The debris also does not follow the CM orbit. For $e=0.9$, only $\approx2\%$ of the debris of the Hills-separated pair is unbound ($\epsilon'>0$), compared with $\approx36\%$ of the collision ejecta. For $e=1.1$, a tail extends to $\epsilon'\approx-\Delta\epsilon'$. Thus $8$--$28\%$ of the debris of the Hills-separated pair ($12$--$53\%$ for the bound pairs) falls back onto the IMBH, even though the CM orbit is hyperbolic.

\section{Conclusion and Discussions}\label{sec:summary}

We have studied the first encounter of circular, equal-mass DWD binaries ($0.5+0.5\,\msol$, $a_0=0.0846\,\rsol$) with a Schwarzschild IMBH of mass $8\times10^3\,\msol$ on bound ($e=0.9$), parabolic ($e=1.0$) and hyperbolic ($e=1.1$) orbits. We combined point-mass integrations over all spin directions of the binary with SPH simulations of selected encounters. Our main findings are the following.

\begin{enumerate}
\item \textit{Survival depends jointly on tidal strength, spin direction and orbit.} About half of the binaries survive at $\beta^b=0.5$ for all three orbits. At $\beta^b=2.0$ this falls to $12.4\%$, $10.1\%$ and $20.0\%$ for $e=0.9$, $1.0$ and $1.1$. At the orbital phase $\psi_i=0^\circ$ adopted here, parabolic encounters are the most destructive for $\beta^b\gtrsim1$, and hyperbolic encounters the least destructive beyond $\beta^b\approx1.2$. This ordering in $e$ changes with $\psi_i$, whereas the decline of the survival fraction with $\beta^b$ holds for every phase. Binaries whose spin is highly inclined to the orbit are the least prone to the Hills mechanism. The most tightly bound survivors occupy narrow, low-inclination structures in $(\vartheta_i,\varphi_i)$.
\item \textit{The outcome is set impulsively near pericentre.} The leading-order tidal work of the IMBH reproduces the outcome of the direct integration. Its peak exceeds $|\epsilon_{\rm b0}|$ by up to three orders of magnitude, in survivors and Hills-separated binaries alike. What separates the two outcomes is the net work left after pericentre, which depends on the orbital phase at which the binary meets the tidal field, relative to its spin direction.
\item \textit{Point masses describe Hills-separated binaries well until the WDs are themselves disrupted.} At $\beta^b\lesssim1$ the two treatments agree. At $\beta^b=1.5$ partial disruption binds the captured core more tightly than the point mass, by $\approx12$--$15\,\epsilon_\odot$, while the kick of the ejected WD agrees with the point-mass value to within $\sim1\%$. At $\beta^b=2.0$ the asymmetric mass loss of the partially disrupted WDs also gives the ejected core an extra kick, raising its velocity by $2$--$6\%$ above the point-mass value.
\item \textit{The most tightly bound point-mass survivors are mergers in reality.} Survivors with $\epsilon_{\rm bf}<-13.4\,\epsilon_\odot$ must transfer mass, and those with $\epsilon_{\rm bf}<-17.7\,\epsilon_\odot$ must collide. In the SPH runs at $\beta^b=1.0$, the WDs collide at their first close approach after pericentre for all three orbits, and the remnant continues on the CM orbit as a single star. At $\beta^b=1.5$ and $2.0$ this holds for $e=0.9$ and $1.0$, where for $e=1.0$ the merger remnant is then partially disrupted, whereas for $e=1.1$ the two partially disrupted WDs remain a close bound pair whose tidal arms interact. The point-mass survivors thus include genuine binaries, interacting pairs and mergers.
\item \textit{The debris is spread over far more energy than the binary's own energy split.} In Hills-separated binaries each partially disrupted WD adds its own tidal spread, so the debris covers $\approx3.5$--$5\,\Delta\epsilon'$. At $\beta^b=1.5$ the debris carries $3$--$6$ times less mass than at $\beta^b=2.0$. The debris does not follow the CM orbit: even for $e=1.1$, $8$--$28\%$ of the stripped mass is bound to the IMBH.
\end{enumerate}

These results translate into two observables.

\textit{Kick velocities and hypervelocity WDs.} The Hills mechanism in DWD--IMBH encounters is an efficient source of hypervelocity WDs. The ejection speed scales as $v_{\rm ej}\sim(2Gm_B/a_0)^{1/2}(M/m_B)^{1/6}$ \citep{Hills1988, Sari}. For a close DWD the small separation more than compensates for the modest mass of the IMBH: this estimate gives $\approx9500~{\rm km\,s^{-1}}$, in agreement with our parabolic encounters. For parabolic orbits, which are the most relevant for clusters, the ejected WD escapes with $v_\infty\approx v_{\rm ej}\approx9500$--$9850~{\rm km\,s^{-1}}$. This is more than an order of magnitude above the escape speeds of globular clusters and of the Milky Way. It is also several times faster than the fastest WDs known, $\approx1000$--$2500~{\rm km\,s^{-1}}$, which are attributed to thermonuclear explosions in binaries \citep{Shen2018, ElBadry2023}. A WD moving at $\sim10^4~{\rm km\,s^{-1}}$ on a trajectory that traces back to a globular cluster would therefore point to an IMBH in that cluster, complementing the hypervelocity stars ejected by the Galactic centre \citep{Brown2015}. At $\beta^b\gtrsim1.5$ the ejected object is a partially stripped, tidally heated and spun-up core rather than a pristine WD, and it moves faster than the point-mass prediction. The velocities and structure of such stars therefore also carry a record of the stellar disruption.

\textit{Fallback rates and light curves.} The energy distribution of the debris maps onto the mass fallback rate through Kepler's third law, $\dot M=(dM/d\epsilon)\,|d\epsilon/dt|$ with $|d\epsilon/dt|=\frac{1}{3}(2\pi GM)^{2/3}t^{-5/3}$. For our parameters, debris with $\epsilon'=-\Delta\epsilon'$ returns after $\approx30$~min and debris at $-4\,\Delta\epsilon'$ after $\approx4$~min. These encounters therefore produce fast transients, with fallback rates far above the Eddington rate of the IMBH \citep{MacLeod2014}. More importantly, the interaction between the two WDs shapes the light curve, and different encounters lead to qualitatively different transients:
\begin{itemize}
\item In Hills-separated binaries two partially disrupted WDs feed the IMBH from different orbits. The fallback is then the sum of two streams offset in energy, with gaps at the energies of the surviving cores, which can produce multi-peaked light curves instead of a single $t^{-5/3}$ decay.
\item The orbit sets how much of this debris returns. For $e=0.9$ nearly all of it is bound and the fallback is truncated, as in eccentric TDEs \citep{Hayasaki2018}. For $e=1.1$ only the bound tail returns, giving a fainter and shorter flare.
\item When the WDs collide on a bound orbit ($e=0.9$), the merger sheds only $0.03$--$0.21\,\msol$, spread over a broad, bimodal range of energies, and about a third of it is unbound. The result is a weak, collision-dominated transient.
\item For $e=1.0$ the merger remnant is itself partially disrupted, so a single-star TDE light curve arises from a $\sim1\,\msol$ merger product.
\item For $e=1.1$ the tidal arms of the two WDs of a bound pair collide, which may power shock emission before accretion sets in.
\end{itemize}
A single class of encounter can thus produce a double TDE, a single TDE of a merger product, a collision-dominated transient, or almost no flare, depending only on the spin direction of the binary, $\beta^b$ and the orbit.

Finally, the first passage is not the end of the story. Many of its products remain bound to the IMBH on short orbits and will return (see trajectories in Figure \ref{traj}):
\begin{itemize}
\item the partially disrupted WD captured from a Hills-separated pair on an $e=0.9$ orbit, after $\approx17$--$20$~min;
\item its separated companion, after $\approx5$~h;
\item the WD captured from a parabolic encounter, after $\approx2$~h;
\item the merger remnant on the $e=0.9$ CM orbit, after $\approx15$--$45$~min.
\end{itemize}
A WD expands as it loses mass, so a partially disrupted WD becomes easier to strip at each passage, and the mass loss can run away towards full disruption \citep{Zalamea2010, MacLeod2014}. Repeated passages of captured cores, of the surviving cores of Hills-separated WDs and of merger remnants could therefore produce sequences of partial TDEs recurring on timescales of minutes to hours. Such sequences are reminiscent of quasi-periodic eruptions \citep{Miniutti2019, King2020}. With pericentres of $25$--$100\,r_g$, these orbits also precess relativistically and emit gravitational waves at $\sim0.1$--$2$~mHz, in the band of the \textit{Laser Interferometer Space Antenna} \citep{Amaro-Seoane2017}. Following these subsequent encounters is the subject of future work, together with the fallback rates and light curves computed directly from the SPH debris, unequal-mass binaries, and the full dependence on the orbital phase of the binary at fixed spin direction. These will provide benchmarks for identifying IMBHs in globular clusters through the hypervelocity WDs and the transients that DWD--IMBH encounters produce.

\begin{center}{\bf Acknowledgements}\end{center}
We acknowledge the support and resources provided by PARAM Sanganak under the National Supercomputing Mission, Government of India, 
at the Indian Institute of Technology Kanpur. The work of AM is supported by Prime Minister’s Research Fellowship by the Ministry of 
Education, Govt. of India. 

\begin{center}{\bf Data Availability Statement}\end{center}

Owing to the large size of the simulation outputs, the data underlying this article will be shared upon reasonable request to the corresponding author. Upon receiving a request, the requested data (processed data underlying the figures and/or raw simulation snapshots) will be deposited in a public repository such as Zenodo, and the link will be shared along with documentation of the data format and scripts for reading and analysing the data.

\appendix

\section{Point-mass trajectories}\label{trajectories}

\begin{figure}[h]
	\epsscale{1.1}
	\plotone{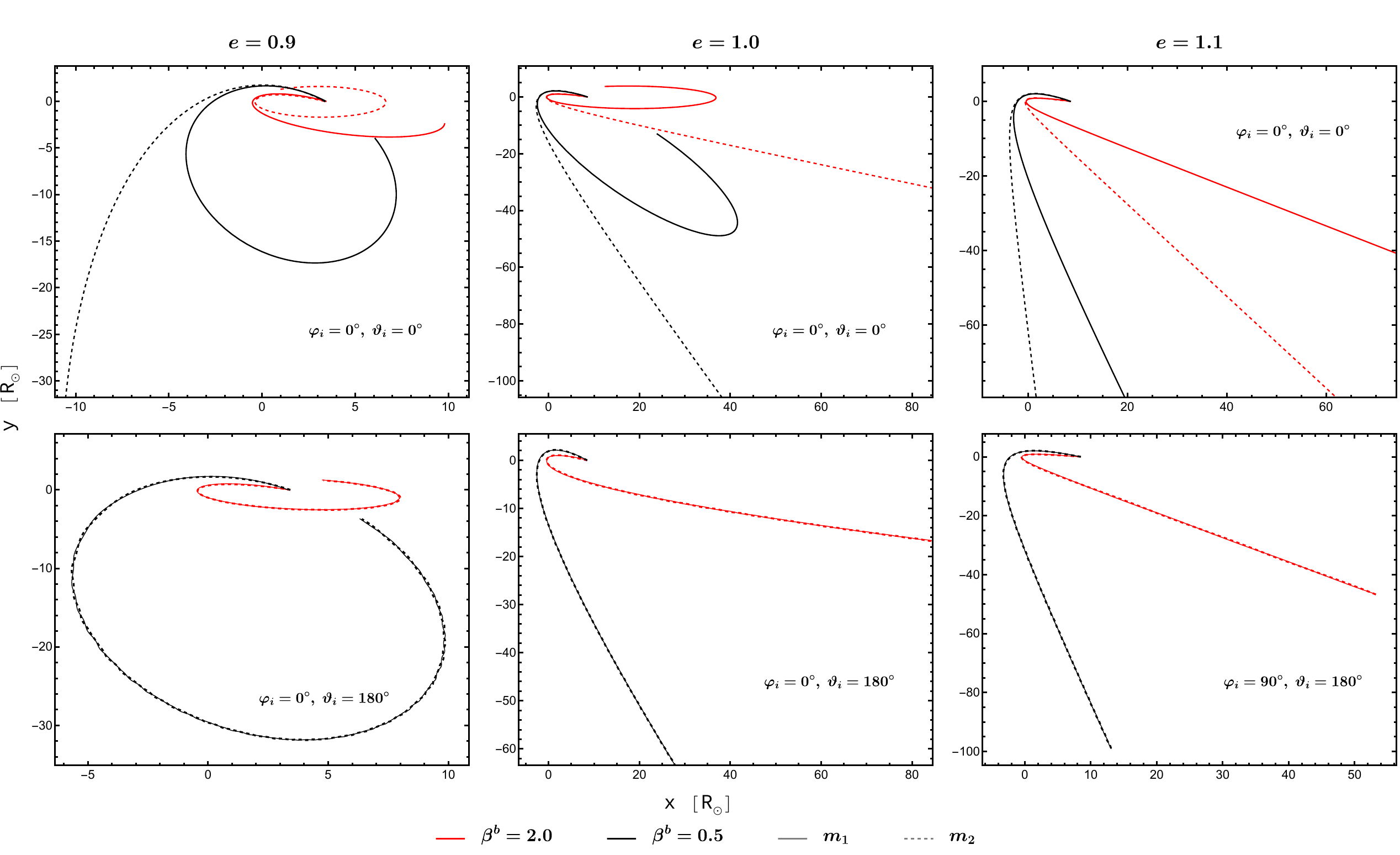}
	\caption{{\small Point-mass trajectories in the $x$--$y$ plane for $\beta^b=0.5$ (black) and $2.0$ (red), with $e=0.9$, $1.0$ and $1.1$ (left to right); solid lines show $m_1$ and dashed lines $m_2$. The binary starts on the $+x$ axis and moves anticlockwise ($\mathbf{L}_o\parallel\hat{z}$). Top row: prograde binaries, $(\varphi_i,\vartheta_i)=(0^\circ,0^\circ)$, which are separated by the Hills mechanism. Bottom row: retrograde binaries, $\vartheta_i=180^\circ$, which survive; the values of $(\varphi_i,\vartheta_i)$ are given in each panel.}}
	\label{traj}
\end{figure}

Figure~\ref{traj} shows the trajectories of the two point masses, obtained by solving Equation~\ref{eom}, for $\beta^b=0.5$ (black) and $2.0$ (red) and for $e=0.9$, $1.0$ and $1.1$ (left to right). The CM pericentre is at $r_p\approx100\,r_g\approx1.7~\rsol$ for $\beta^b=0.5$ and at $25\,r_g\approx0.42~\rsol$ for $\beta^b=2.0$. Since $\vartheta_i=0^\circ$ or $180^\circ$ in all panels, the binary orbits in the $x$--$y$ plane, so the projection shows the full motion.

For prograde binaries ($\varphi_i=\vartheta_i=0^\circ$, top row) the Hills mechanism separates the two components at both tidal strengths, and the CM orbit decides their fate. For $e=0.9$ both WDs remain bound to the IMBH after the split, one on a tighter and the other on a wider orbit than that of the CM. 
For $e=1.0$, $m_1$ is captured onto a bound, highly eccentric orbit while $m_2$ escapes. For $e=1.1$ both WDs escape on diverging hyperbolic trajectories.

For retrograde binaries ($\vartheta_i=180^\circ$, bottom row; $\varphi_i=0^\circ$ for $e=0.9$ and $1.0$, and $90^\circ$ for $e=1.1$) the binary survives the encounter. The binary separation ($a_0\approx0.08~\rsol$) is negligible on the scale of the orbit, so the two tracks are indistinguishable and the binary simply follows the CM orbit. The bound orbits for $e=0.9$ do not close because of relativistic apsidal precession, $\Delta\phi\approx6\pi r_g/p$ per orbit, which is $\approx23^\circ$ for $\beta^b=2.0$ ($p\approx48\,r_g$) and $\approx6^\circ$ for $\beta^b=0.5$ ($p\approx190\,r_g$).

\section{Grid resolution and orbital phase}\label{app:psi}

\begin{figure}[H]
	\epsscale{0.6}
	\plotone{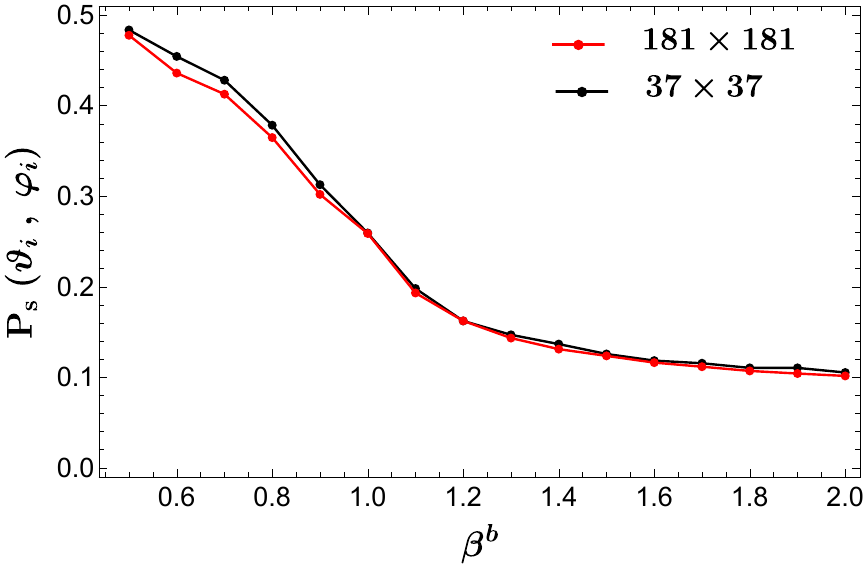}
	\caption{{\small Survival fraction ${\rm P_s}$ against $\beta^b$ for the parabolic orbit ($e=1.0$) at $\psi_i=0^\circ$, computed on the $181\times181$ grid of the main text (red) and on a coarser $37\times37$ grid (black).}}
	\label{Ps_res}
\end{figure}

Figure~\ref{Ps_res} compares the survival fraction ${\rm P_s}$ for the parabolic orbit at $\psi_i=0^\circ$ on the $181\times181$ grid used in the main text ($1^\circ$ steps in $\vartheta_i$ and $\varphi_i$) with that on a coarser $37\times37$ grid ($5^\circ$ steps). The two agree to within $\approx0.02$ for $\beta^b\lesssim0.8$ and to within $\approx0.005$ for $\beta^b\geq1.0$. The coarser grid is therefore sufficient to follow ${\rm P_s}(\beta^b)$, and we use it below to explore the orbital phase $\psi_i$, which is fixed at $0^\circ$ in the main text. Since the two WDs have equal masses, $\psi_i$ and $\psi_i+180^\circ$ describe the same binary, so $\psi_i\in[0^\circ,180^\circ)$ covers all phases.

\begin{figure}[H]
	\gridline{\fig{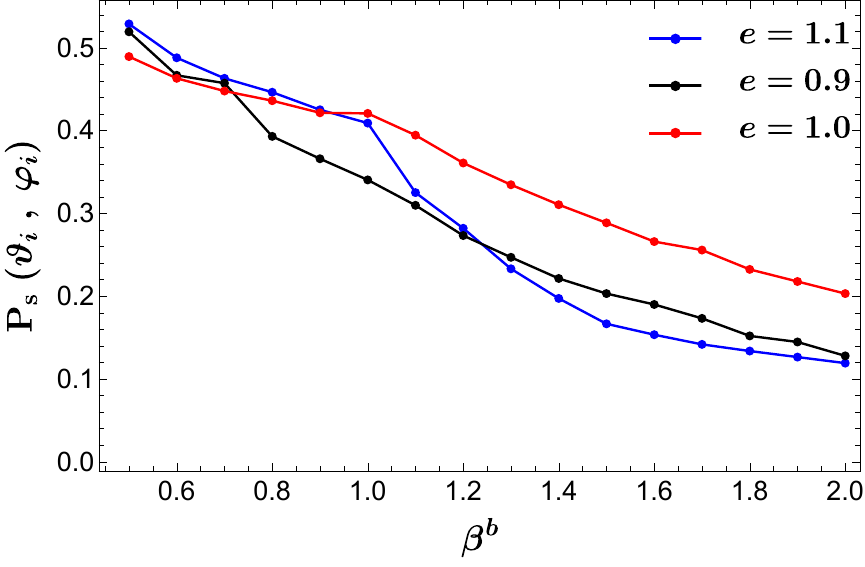}{0.49\textwidth}{(a)}
		\fig{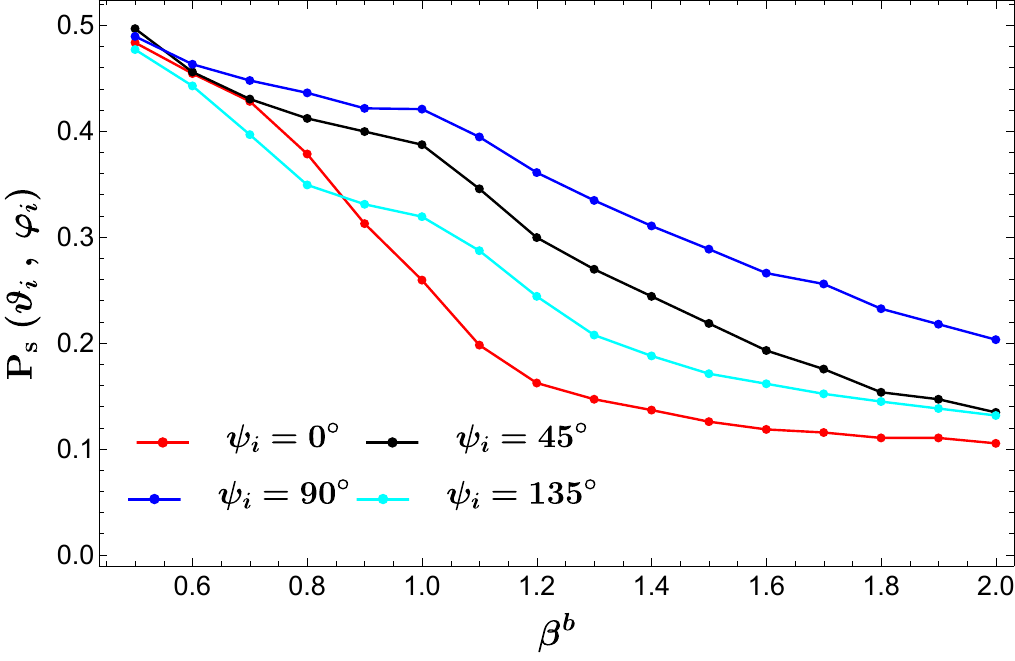}{0.49\textwidth}{(b)}}
	\caption{{\small Survival fraction ${\rm P_s}$ against $\beta^b$ on the $37\times37$ grid. (a) $\psi_i=90^\circ$ for $e=0.9$ (black), $1.0$ (red) and $1.1$ (blue); compare Figure~\ref{BinFraction} for $\psi_i=0^\circ$. (b) Parabolic orbit ($e=1.0$) for $\psi_i=0^\circ$ (red), $45^\circ$ (black), $90^\circ$ (blue) and $135^\circ$ (cyan).}}
	\label{Ps_psi}
\end{figure}

Figure~\ref{Ps_psi} shows ${\rm P_s}$ for $\psi_i=90^\circ$ and all three orbits (left), and for the parabolic orbit at $\psi_i=0^\circ$, $45^\circ$, $90^\circ$ and $135^\circ$ (right). In every case ${\rm P_s}$ decreases with increasing $\beta^b$, from $\approx0.5$ at $\beta^b=0.5$. How far it falls, however, depends on $\psi_i$. For the parabolic orbit the four phases agree to within $\approx0.02$ at $\beta^b=0.5$, but spread apart as the encounter deepens: ${\rm P_s}$ ranges from $0.26$ ($\psi_i=0^\circ$) to $0.42$ ($\psi_i=90^\circ$) at $\beta^b=1.0$, and from $0.10$ to $0.20$ at $\beta^b=2.0$.
Of the four phases, $\psi_i=0^\circ$ is the most destructive for $\beta^b\gtrsim0.9$.

The ordering between the three orbits also changes with $\psi_i$. At $\psi_i=90^\circ$, the parabolic orbit is the most survivable for $\beta^b\gtrsim1.0$, and beyond $\beta^b\approx1.25$ the ordering is ${\rm P_s}(e=1.0)>{\rm P_s}(e=0.9)>{\rm P_s}(e=1.1)$, the reverse of that at $\psi_i=0^\circ$ for the parabolic and hyperbolic orbits. At $\beta^b=2.0$, for example, ${\rm P_s}=0.13$, $0.20$ and $0.12$ for $e=0.9$, $1.0$ and $1.1$, compared with $0.12$, $0.10$ and $0.20$ at $\psi_i=0^\circ$. The outcome depends on where the two WDs lie on their orbit when the binary reaches pericentre, that is, approximately on $\psi_i+\Omega_b t_{\rm in}$ (Section~\ref{sec:2}). At fixed $\psi_i$, the three orbits have different infall times $t_{\rm in}$ and so bring the binary to pericentre at different phases; changing $\psi_i$ shifts all of them and reorders the three orbits. The decline of ${\rm P_s}$ with $\beta^b$ and its dependence on the spin direction, which are the focus of this work, are thus robust, whereas the ordering in $e$ is specific to a given $\psi_i$.

\end{document}